\documentclass[10pt,letterpaper]{article}
\usepackage{amsmath,amssymb,mathtools}
\usepackage{graphicx}
\usepackage{placeins}
\usepackage{siunitx}
\usepackage{rg-preprint}

\IfFileExists{derived_macros.tex}{

\newcommand{\UmaDaSoapCutRatio}{2.8}

\newcommand{\UmaDaAceCutRatio}{2.7}

\newcommand{\UmaDaMorseCutRatio}{2.3}

\newcommand{\MlipUmaRiemCertified}{25}
\newcommand{\MlipUmaRiemAll}{27}
\newcommand{\MlipCartConcertedConv}{12}
\newcommand{\MlipRiemMatchedPairs}{35}
\newcommand{\MlipRiemFewerCalls}{30}

\newcommand{\TheoryCritCount}{5}
\newcommand{\TheoryIndexMatched}{5}
\newcommand{\TheoryBasinChangedPct}{21}
\newcommand{\TheoryBasinGrid}{200}
\newcommand{\TheoryBasinStarts}{34,952}
\newcommand{\MlipEdTableRows}{01 HCN ($0^\circ$) & 1377* & \textbf{97} & \textbf{97} & \textbf{97} & 1397* & \textbf{197} & \textbf{197} & \textbf{197} \\
01 HCN ($30^\circ$) & 455 & \textbf{97} & \textbf{97} & \textbf{97} & 1402* & \textbf{217} & \textbf{217} & \textbf{217} \\
03 $\mathrm{H_2CO}$ ($0^\circ$) & 1188 & \textbf{502} & 1262* & 662 & 713 & \textbf{557} & 1002 & 1052 \\
03 $\mathrm{H_2CO}$ ($30^\circ$) & 1367* & \textbf{492} & 1262* & 662 & 883 & \textbf{567} & 1137 & 877 \\
14 Vinyl alc. ($0^\circ$) & 387 & \textbf{237} & 272 & 252 & 422 & 247 & 282 & \textbf{232} \\
14 Vinyl alc. ($30^\circ$) & 467 & 282 & 247 & \textbf{242} & 362 & \textbf{222} & 257 & 242 \\
19 HNCCS & 361 & \textbf{307} & 602 & 407 & 661 & \textbf{397} & 622 & 542 \\
09 Diels--Alder (16 at.) & 544 & \textbf{197} & 202 & 232 & 439 & \textbf{222} & \textbf{222} & 242 \\
17 Claisen (14 at.) & 1423$^\dagger$ & \textbf{732} & 907 & 802 & 1387* & 637 & 707 & \textbf{607} \\}

\newcommand{\RotHtwoCoMorseFailedAngles}{120, 180}

\newcommand{\ClaisenIrcOasMaxDr}{0.017}
\newcommand{\ClaisenIrcOasLam}{-16.6}
\newcommand{\ClaisenIrcOasMaxDp}{0.051}
\newcommand{\ClaisenIrcOasConnectCount}{3}

\newcommand{\ClaisenIrcCartBranchSpanMeV}{7}

\newcommand{\ClaisenIrcOasCtwoOfive}{1.86}
\newcommand{\ClaisenIrcOasCzeroCfour}{2.20}

\newcommand{\RgminRunsTotal}{84}
\newcommand{\RgminSolversTotal}{7}

\newcommand{\RgminSoapSameMinTasks}{10}

\newcommand{\RgminSoapSameMinEvals}{186}

\newcommand{\RgminSoapOtherMinTasks}{2}

\newcommand{\RgminEuclSameMinEvals}{211}

\newcommand{\SylHtwoCoKEucl}{40.75}
\newcommand{\SylHtwoCoKRiem}{40.75}

\newcommand{\SylVinylKEucl}{60.62}
\newcommand{\SylVinylKRiem}{38.60}

\newcommand{\SylDaKEucl}{789.61}
\newcommand{\SylDaKRiem}{266.39}
\newcommand{\SylDaRatio}{2.96}

\newcommand{\SylClaisenKEucl}{344.51}
\newcommand{\SylClaisenKRiem}{114.00}
\newcommand{\SylClaisenRatio}{3.02}

\newcommand{\XtbRiemCertified}{11}
\newcommand{\XtbRiemAll}{11}

\newcommand{\XtbHcnRotKabschCalls}{3000}
\newcommand{\XtbVinylRotKabschCalls}{3005}
\newcommand{\XtbVinylIdppCartCalls}{402}
\newcommand{\XtbVinylIdppSoapCalls}{237}
\newcommand{\XtbTotalConvCount}{15}
\newcommand{\XtbTotalRunCount}{18}

\newcommand{\MsSeedCount}{32}
\newcommand{\MsSeedLaunches}{36}

\newcommand{\MsSeedMdimIters}{140}
\newcommand{\MsSeedEuclIters}{140}
\newcommand{\MsSeedCartHits}{17.2}
\newcommand{\MsSeedCartUnique}{4.8}
\newcommand{\MsSeedCartCalls}{19,787}

\newcommand{\MsSeedMdimHits}{31.8}

\newcommand{\MsSeedMdimCalls}{12,791}

\newcommand{\MsSeedMdimHitDiff}{+14.5}
\newcommand{\MsSeedMdimHitDiffSe}{0.5}
\newcommand{\MsSeedMdimHitWins}{32}

\newcommand{\MsSeedMdimCallsDiff}{-6,996}

\newcommand{\MsSeedMdimDeflHits}{30.9}

\newcommand{\OcinebCartCert}{14}
\newcommand{\OcinebCartTotal}{18}

\newcommand{\OcinebSoapCert}{15}
\newcommand{\OcinebSoapTotal}{18}

\newcommand{\OcinebSoapMetricCert}{18}
\newcommand{\OcinebSoapMetricTotal}{18}

\newcommand{\ArchiveCsvCount}{29}

}{}
\IfFileExists{stats_macros.tex}{

\newcommand{\MlipAceCiCallsRatio}{0.71}
\newcommand{\MlipAceCiCallsRatioLo}{0.56}
\newcommand{\MlipAceCiCallsRatioHi}{0.90}

\newcommand{\MlipMorseCiCallsRatio}{0.67}
\newcommand{\MlipMorseCiCallsRatioLo}{0.54}
\newcommand{\MlipMorseCiCallsRatioHi}{0.84}

\newcommand{\MlipSoapCiCallsRatio}{0.56}
\newcommand{\MlipSoapCiCallsRatioLo}{0.45}
\newcommand{\MlipSoapCiCallsRatioHi}{0.71}

\newcommand{\MlipSoapCiPetCallsRatio}{0.64}

\newcommand{\MlipSoapCiUmaCallsRatio}{0.50}

\newcommand{\MlipSoapMetricOciCallsRatio}{0.84}
\newcommand{\MlipSoapMetricOciCallsRatioLo}{0.67}
\newcommand{\MlipSoapMetricOciCallsRatioHi}{1.05}

\newcommand{\MlipSoapOciCallsRatio}{1.43}
\newcommand{\MlipSoapOciCallsRatioLo}{1.14}
\newcommand{\MlipSoapOciCallsRatioHi}{1.80}

\newcommand{\MlipSoapCiSuccOr}{4.88}
\newcommand{\MlipSoapCiSuccOrLo}{1.38}
\newcommand{\MlipSoapCiSuccOrHi}{18}
\newcommand{\MlipSoapCiSuccPbelow}{0.01}

\newcommand{\NebSmallAceCallsRatio}{0.49}
\newcommand{\NebSmallAceCallsRatioLo}{0.29}
\newcommand{\NebSmallAceCallsRatioHi}{0.89}

\newcommand{\NebSmallMorseCallsRatio}{0.36}
\newcommand{\NebSmallMorseCallsRatioLo}{0.23}
\newcommand{\NebSmallMorseCallsRatioHi}{0.60}

\newcommand{\NebSmallSoapCallsRatio}{0.39}
\newcommand{\NebSmallSoapCallsRatioLo}{0.25}
\newcommand{\NebSmallSoapCallsRatioHi}{0.63}

\newcommand{\NebSmallSoapSuccOr}{1.86}
\newcommand{\NebSmallSoapSuccOrLo}{0.44}
\newcommand{\NebSmallSoapSuccOrHi}{8.31}

\newcommand{\RgminLindhCallsRatio}{2.14}

\newcommand{\TablBisectorCallsRatio}{1.25}

\newcommand{\TablSplineCallsRatio}{1.66}

\newcommand{\MlipSoapMetricOciVsCiCallsRatio}{0.65}
\newcommand{\MlipSoapMetricOciVsCiCallsRatioLo}{0.53}
\newcommand{\MlipSoapMetricOciVsCiCallsRatioHi}{0.80}

\newcommand{\MlipCartCiUmaSuccProb}{0.82}
\newcommand{\MlipCartCiUmaSuccProbLo}{0.63}
\newcommand{\MlipCartCiUmaSuccProbHi}{0.93}

\newcommand{\MlipSoapCiUmaSuccProb}{0.92}
\newcommand{\MlipSoapCiUmaSuccProbLo}{0.76}
\newcommand{\MlipSoapCiUmaSuccProbHi}{0.98}

\newcommand{\MlipSuccSigmaTask}{2.61}

\newcommand{\LooBandCallsFullDiff}{-4.8}
\newcommand{\LooBandCallsFullSe}{4.6}

\newcommand{\LooBandCallsMainDiff}{-15.7}
\newcommand{\LooBandCallsMainSe}{5.7}

\newcommand{\RgminDataEuclRuns}{12}

\newcommand{\TangentDataImprovedRuns}{8}

}{}
\IfFileExists{macros.tex}{

\newcommand{\WorstFdJacErr}{4.25e-10}
\newcommand{\WorstInvErr}{4.44e-16}

\newcommand{\ReadconWorstErr}{0.00e+00}

\newcommand{\SoapThreeTwentyOverhead}{1.13}
\newcommand{\XtbHcnCartCalls}{1387}
\newcommand{\XtbHcnSoapCalls}{147}
\newcommand{\XtbHcnAceCalls}{127}
\newcommand{\XtbHcnMorseCalls}{127}
\newcommand{\XtbHcnRotCartCalls}{620}
\newcommand{\XtbHcnRotSoapCalls}{157}
\newcommand{\XtbHcnRotAceCalls}{137}
\newcommand{\XtbHcnRotMorseCalls}{132}
\newcommand{\XtbHcnBarrier}{3.175}
\newcommand{\XtbVinylCartCalls}{302}
\newcommand{\XtbVinylSoapCalls}{147}
\newcommand{\XtbVinylMorseCalls}{177}
\newcommand{\XtbVinylRotCartCalls}{477}
\newcommand{\XtbVinylRotSoapCalls}{177}
\newcommand{\XtbVinylRotMorseCalls}{192}
\newcommand{\XtbVinylBarrier}{2.672}
\newcommand{\MlipTotalRuns}{78}
\newcommand{\MlipCartConv}{13}
\newcommand{\MlipCartTotal}{18}
\newcommand{\MlipKabschConv}{0}
\newcommand{\MlipKabschTotal}{6}
\newcommand{\MlipRiemConv}{52}
\newcommand{\MlipRiemTotal}{54}
\newcommand{\MlipMetaRiemConv}{27}
\newcommand{\MlipMetaRiemTotal}{27}

\newcommand{\UmaDaCartCalls}{544}
\newcommand{\UmaDaSoapCalls}{197}
\newcommand{\UmaDaAceCalls}{202}
\newcommand{\UmaDaMorseCalls}{232}
\newcommand{\UmaDaBarrier}{0.871}
\newcommand{\UmaClaisenCartCalls}{1423}
\newcommand{\UmaClaisenCartBarrier}{2.264}

\newcommand{\UmaClaisenSoapBarrier}{1.342}

\newcommand{\MetaDaCartCalls}{439}
\newcommand{\MetaDaSoapCalls}{222}
\newcommand{\MetaDaAceCalls}{222}
\newcommand{\MetaDaMorseCalls}{242}

\newcommand{\MetaClaisenBarrier}{1.326}

\newcommand{\RgminSoapPreconConv}{12}
\newcommand{\RgminSoapPreconTotal}{12}

\newcommand{\RgminMorsePreconConv}{12}
\newcommand{\RgminMorsePreconTotal}{12}

\newcommand{\RgminSoapManifoldConv}{12}
\newcommand{\RgminSoapManifoldTotal}{12}

\newcommand{\RgminMorseManifoldConv}{12}
\newcommand{\RgminMorseManifoldTotal}{12}

\newcommand{\TablImprovedConv}{8}
\newcommand{\TablImprovedTotal}{8}

\newcommand{\TablDnebConv}{8}
\newcommand{\TablDnebTotal}{8}

\newcommand{\SylvesterChecked}{4}
\newcommand{\SylvesterMatched}{4}

\newcommand{\GprDescTotalTraj}{386}

\newcommand{\RotSweepCartConv}{7}
\newcommand{\RotSweepCartTotal}{14}

\newcommand{\RotSweepCartHcnMinCalls}{405}
\newcommand{\RotSweepCartHcnMaxCalls}{965}

\newcommand{\RotSweepCartHtwoCoMinCalls}{1188}

\newcommand{\RotSweepKabschConv}{0}
\newcommand{\RotSweepKabschTotal}{14}

\newcommand{\RotSweepSoapConv}{14}
\newcommand{\RotSweepSoapTotal}{14}

\newcommand{\RotSweepSoapHcnMinCalls}{97}

\newcommand{\RotSweepSoapHtwoCoMinCalls}{467}
\newcommand{\RotSweepSoapHtwoCoMaxCalls}{932}
\newcommand{\RotSweepMorseConv}{12}
\newcommand{\RotSweepMorseTotal}{14}

\newcommand{\ClaisenIrcSoapBarrier}{1.342}

\newcommand{\ClaisenIrcCartLam}{-0.012}

\newcommand{\ClaisenIrcCartCtwoOfive}{2.74}
\newcommand{\ClaisenIrcCartCzeroCfour}{4.05}

}{%
  \newcommand{\WorstFdJacErr}{TBD}%
  \newcommand{\WorstInvErr}{TBD}%
  \newcommand{\ReadconWorstErr}{TBD}%
  \newcommand{\SoapThreeTwentyOverhead}{TBD}%
  \newcommand{\XtbHcnCartCalls}{TBD}%
  \newcommand{\XtbHcnSoapCalls}{TBD}%
  \newcommand{\XtbHcnAceCalls}{TBD}%
  \newcommand{\XtbHcnMorseCalls}{TBD}%
  \newcommand{\XtbHcnRotCartCalls}{TBD}%
  \newcommand{\XtbHcnRotSoapCalls}{TBD}%
  \newcommand{\XtbHcnRotAceCalls}{TBD}%
  \newcommand{\XtbHcnRotMorseCalls}{TBD}%
  \newcommand{\XtbHcnBarrier}{TBD}%
  \newcommand{\XtbVinylCartCalls}{TBD}%
  \newcommand{\XtbVinylSoapCalls}{TBD}%
  \newcommand{\XtbVinylMorseCalls}{TBD}%
  \newcommand{\XtbVinylRotCartCalls}{TBD}%
  \newcommand{\XtbVinylRotSoapCalls}{TBD}%
  \newcommand{\XtbVinylRotMorseCalls}{TBD}%
  \newcommand{\XtbVinylBarrier}{TBD}%
}

\rgpreprintlabel{}
\rgshorttitle{Scale-normalized Riemannian descriptor metric for PES exploration}
\rgorcid{0000-0002-2393-8056}
\rgaffil{TurtleTech ehf., Reykjavik, Iceland \quad$\cdot$\quad Science Institute, University of Iceland, VR-III, 107 Reykjavik, Iceland\\[0.12em]SURF B.V., Amsterdam, The Netherlands}
\rgemail{rgoswami@ieee.org}
\rgkeywords{nudged elastic band, Riemannian geometry, SOAP, ACE, transition-state search, machine-learning interatomic potentials.}
\title{A Scale-Normalized Riemannian Descriptor Metric for Potential Energy Surface Exploration}
\author{Rohit Goswami}
\date{\today}
\begin{document}

\maketitle

\begin{abstract}
Relaxation, path optimization and saddle search on a
potential energy surface take steps whose length a metric sets.
Cartesian coordinates weight stiff stretches, soft torsions and rigid rotations
alike, and bonded internal coordinates may fail when bonds break. Here, we present a Riemannian metric obtained by pulling symmetry-invariant descriptors
back through their analytic Jacobians, regularized in closed form by Oracle
Approximating Shrinkage. Any positive-definite metric preserves every
stationary point, its Morse index and the barriers entering adaptive kinetic
Monte Carlo. The basins of attraction, and with them the saddle a search
reaches, depend on it. On two machine-learned interatomic potentials, Riemannian climbing-image nudged elastic bands reach
\MlipRiemConv{}/\MlipRiemTotal{} certified index-1 saddles (transition structures) with
\MlipSoapCiCallsRatio{}\(\times\) (SOAP) to
\MlipAceCiCallsRatio{}\(\times\) (ACE) the Cartesian force calls, against
\MlipCartConcertedConv{}/\MlipCartTotal{} concerted saddles for Cartesian bands.
With its hand-off measured in the same metric, off-path climbing-image NEB
certifies \OcinebSoapMetricCert{}/\OcinebSoapMetricTotal{}. It
also serves relaxation and multi-saddle search.
\end{abstract}

Determining the mechanism and rate of thermally activated atomic rearrangements
requires locating stationary points and connecting pathways on a
high-dimensional potential energy surface
(PES)~\cite{eyringActivatedComplexChemical1935,vineyardFrequencyFactorsIsotope1957,walesEnergyLandscapes2003,millsReversibleWorkTransition1995,goswamiEfficientExplorationThesis2025}.
Within harmonic transition state theory (HTST), the transition state is a
dividing hyperplane passing through a first-order saddle point, referred to
here as the transition structure (TS), where forces vanish and the Hessian has
one negative eigenvalue. Along a minimum-energy path (MEP), the TS marks the
energy
maximum~\cite{jonssonNudgedElasticBand1998,henkelmanClimbingImageNudged2000}.
Four calculations recur in mechanism discovery. Local relaxation and global
search~\cite{goswamiAnnealGlobalOptimization2023} locate minima. Double-ended
path optimization connects known basins. Single-ended minimum-mode following
(MMF)~\cite{henkelmanDimerMethodFinding1999,henkelmanLongTimeScale2001,laiAutomaticProcessExploration2025,malekDynamicsLennardJonesClusters2000,poberznikPARTnPluginImplementation2024,gundeExploringPotentialEnergy2024,goswamiBayesianHierarchicalModels2025}
and its precursors~\cite{voterHyperdynamicsAcceleratedMolecular1997,barkemaEventBasedRelaxationContinuous1996}
apply when products are unknown, and surrogate-assisted
search~\cite{goswamiEfficientImplementationGaussian2025,goswamiAdaptivePruningIncreased2026,goswamiTutorialReviewBayesian2026}
when forces are expensive.

These calculations are usually carried out in Cartesian coordinates or in
connectivity-based internal coordinates. The double-ended methods include
climbing-image nudged elastic band
(CI-NEB)~\cite{henkelmanClimbingImageNudged2000,henkelmanImprovedTangentEstimate2000},
its off-path climbing-image (OCI-NEB)~\cite{goswamiOptimalClimbingImage2026}
and Gaussian-process-accelerated~\cite{koistinenNudgedElasticBand2017,goswamiTutorialReviewBayesian2026,goswamiEfficientImplementationGaussian2025,goswamiAdaptivePruningIncreased2026,goswamiGPRidgeGaussianprocess2026,zhangInstantonLineIntegral2025}
forms, automated and solid-state
NEB~\cite{sheppardGeneralizedSolidstateNudged2012,kolsbjergAutomatedNeb2016,parkHighThroughput2025},
constrained double-ended
search~\cite{sommer-jorgensenCOMPASSDoubleendedSaddle2024}, and
string~\cite{eStringMethodStudy2002,eSimplifiedImprovedString2007,petersGrowingStringMethod2004,zimmermanGrowingStringMethod2013,marksFreezingStringInternal2025}
methods. NEB implementations commonly pair energy-weighted
springs~\cite{asgeirssonNudgedElasticBand2021} with quasi-Newton
optimizers~\cite{sheppardOptimizationMethodsFinding2008}, and can be
orchestrated reproducibly~\cite{goswamiReproducibleOrchestrationBest2026}. Even
when started from image-dependent pair potential
(IDPP)~\cite{smidstrupImprovedInitialGuess2014} or
geodesic~\cite{zhuGeodesicInterpolationReaction2019,haitGeodesicMachineLearned2025}
paths, Cartesian bands may stall because the Euclidean inner product gives stiff
stretches, soft torsions and rigid rotations the same weight. Redundant and
delocalized internal
coordinates~\cite{pulayGeometryOptimizationRedundant1992,bakerGenerationUseDelocalized1996,pengUsingRedundantInternal1996,bakkenEfficientOptimizationMolecular2002,kudinRedundantInternalCoordinate2001,buckoGeometryOptimizationPeriodic2005}
and bonding-guided saddle
optimizers~\cite{birkholzUsingBondingGuide2015,hermesSellaOpenSourceAutomationFriendly2022}
reduce the covalent stiffness disparity, but their bond graphs may break during
dissociation, homonuclear cluster isomerization and surface diffusion. Smooth
structural descriptors need no bond graph, and they encode rigid-body and
permutation symmetries
differentiably~\cite{damewoodRepresentationsMaterialsMachine2023}. Examples are
atom-centered symmetry
functions~\cite{behlerGeneralizedNeuralNetworkRepresentation2007}, the bispectrum of the Gaussian
Approximation Potential (GAP)~\cite{bartokGaussianApproximationPotentials2010}
and of the Spectral Neighbor Analysis Potential
(SNAP)~\cite{thompsonSpectralNeighborAnalysis2015}, Smooth Overlap of Atomic Positions
(SOAP)~\cite{bartok2013representing,deComparingMoleculesSolids2016,willattAtomdensityRepresentationsMachine2019,musilPhysicsInspiredStructuralRepresentations2021}, the
Faber--Christensen--Huang--Lilienfeld (FCHL)
representation~\cite{christensenFCHLRevisitedFaster2020}, the Atomic Cluster Expansion
(ACE)~\cite{drautzAtomicClusterExpansion2019,dussonAtomicClusterExpansion2022},
the density correlations behind Wigner kernels~\cite{bigiWignerKernelsBodyordered2024}, Steinhardt and
topological order
parameters~\cite{steinhardt1983bond,lechnerAccurateDeterminationCrystal2008,prerRoh19,Goswami2020,goswamiDseamsV21502026},
and pairwise Morse~\cite{zhuGeodesicInterpolationReaction2019} or inverse-distance
coordinates~\cite{koistinenNudgedElasticBandInverse2019}. We call a descriptor used
as a coordinate map a descriptor chart.

Descriptors have so far served interatomic
potentials~\cite{kalitaMachineLearningInteratomic2025,batatiaDesignSpaceE3equivariant2025,kovacsMACEOFF2025}
direct TS
predictors~\cite{choiPredictionTransitionState2023} and potential-driven TS searches~\cite{yuanAnalyticalHessian2024,wanderCatTSunamiAcceleratingTransition2024}.
Two problems arise when they are used as optimization coordinates. First,
squared Jacobian Frobenius norms differ by a factor above \(10^{3}\) between
descriptor families on HCN (Results), and no constant Tikhonov ridge suits them
all. Second, symmetry-invariant charts fold at symmetric saddles, where the
descriptor derivative along the reaction coordinate vanishes and
finite-difference chords point away from the reaction coordinate.
Descriptor libraries also commonly depend on C++ or deep-learning
runtimes~\cite{bigiMetatensorMetatomicFoundational2025}, which standalone atomistic optimizers such as
eOn~\cite{chillEonSoftwareLong2014,rohitgoswamiTheochemuieonV3712026} link only as optional components and which compiled scientific codes in
Fortran~\cite{stateOfFortran2022}, C++~\cite{sallermannFlowyHighPerformance2025} and Rust~\cite{goswamiRsxHighperformanceStreaming2026} are built without.

Herein, we describe a scale-normalized Riemannian descriptor pullback metric,
\(G_{\lambda}(x) = J_Z(x)^{\top} J_Z(x) + \lambda_{\mathrm{eff}}(x) I\), where
\(J_Z\) is the descriptor Jacobian on the constraint-free subspace. The ridge
\(\lambda_{\mathrm{eff}}\) scales a dimensionless \(\lambda\) by the mean
eigenvalue of \(J_Z^{\top} J_Z\), and Oracle Approximating Shrinkage
(OAS)~\cite{chenShrinkageAlgorithmsMmse2010}, a refinement of Ledoit--Wolf shrinkage~\cite{ledoitWellconditionedEstimatorLargedimensional2004},
a closed-form covariance shrinkage estimator, sets
\(\lambda = \lambda_{\mathrm{OAS}}(x)\) (Methods). A ridge-regularized
\(J^{\top} J\) is the damped Gauss--Newton form and, with the Fisher matrix in place of \(J^{\top} J\), the natural-gradient
form~\cite{amariNaturalGradientWorks1998}. Geodesic interpolation uses a
Morse-pair pullback metric for the initial path
alone~\cite{zhuGeodesicInterpolationReaction2019}, preconditioned NEB rescales
the band forces~\cite{makriPreconditioningNudgedElastic2019}, and
inverse-distance NEB places pair distances in the covariance of a
surrogate~\cite{koistinenNudgedElasticBandInverse2019}. The metric described
here takes any differentiable descriptor, fixes its ridge in closed form,
stays regular at a symmetry fold, and is kept from relaxation through path
optimization to saddle search.

A displacement \(\delta x\) has squared length
\((Z^{\top}\delta x)^{\top} G_{\lambda}\,(Z^{\top}\delta x)\), the squared change
it causes in the descriptor plus a ridge-weighted Euclidean term. Steepest
descent follows \(-Z G_{\lambda}^{-1} Z^{\top}\nabla E\), with shorter steps along directions in which
the descriptor changes quickly. Whenever \(\lambda > 0\) and
\(\|J_Z(x)\|_F > 0\) (and globally under the OAS fallback
\(\hat{G}_{\mathrm{OAS}}(0) = I\)), the metric is positive definite, which is
the one hypothesis of Proposition~1 (Methods) on stationary points and Morse
indices. Harmonic prefactors are computed from the mass-weighted Hessian, and a
saddle found with the metric enters an adaptive kinetic Monte Carlo (aKMC)
event catalog~\cite{henkelmanLongTimeScale2001} unchanged. Conversely, the
basins of attraction depend on the metric, as is known for steepest-descent
reaction paths~\cite{fukuiFormulationReactionCoordinate1970,tachibanaDifferentialGeometryChemically1978,fukuiPathChemicalReactions1981,quappAnalysisConceptMinimum1984,walesEnergyLandscapes2003}. The minimum that a steepest-descent path
reaches from a given start, and the saddles that a search from a minimum finds
first, both follow the metric (Fig.~\ref{fig:theory}). On \MlipCartTotal{}
foundation-potential tasks, Riemannian CI-NEB with the SOAP, ACE and Morse-pair
charts reaches \MlipRiemConv{}/\MlipRiemTotal{} certified index-1 saddles.
Cartesian CI-NEB reaches the concerted saddle on
\MlipCartConcertedConv{}/\MlipCartTotal{}.
\section*{Results}

\subsection*{Invariant stationary points and metric-dependent basins}

Proposition~1 (Methods) applies to the trace-normalized pullback metric
because \(\hat{G}_{\mathrm{OAS}}(x) \succ 0\) on the constraint-free subspace.
The saddles that a finite search finds, and the completeness of the resulting
catalog, depend on the metric.

\begin{figure}[t]
  \centering
  \includegraphics[width=\textwidth]{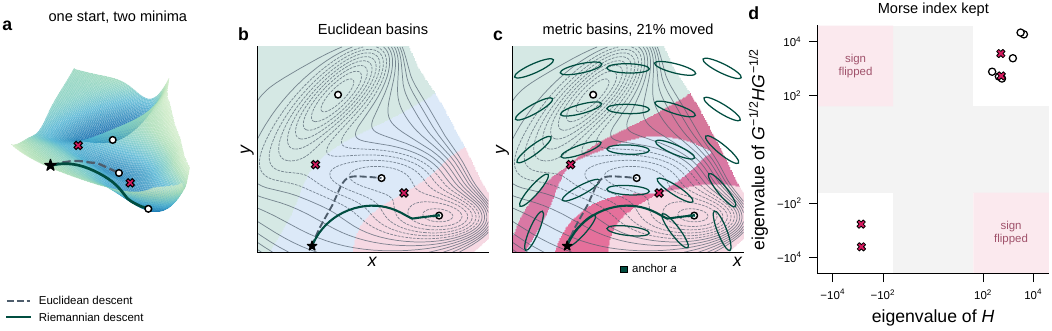}
  \caption{\textbf{Proposition~1 and the change of basins on the M\"uller--Brown surface.}
  The chart is \(p(x) = 1/\|x - a\|\), the inverse distance to one anchor \(a\) (square), and the metric is \(G = J^{\top}J + \lambda_{\mathrm{eff}} I\) with \(\lambda = 0.1\), normalized to unit mean eigenvalue. Circles, minima; crosses, transition structures; star, the common start.
  \textbf{a}, The surface in relief with Euclidean (dashed) and Riemannian (solid) steepest descent, \(\dot{x} = -G^{-1}\nabla E\), from one start.
  \textbf{b}, Euclidean basins colored by terminal minimum.
  \textbf{c}, Basins in the metric with unit ellipses of \(G(x)^{-1}\); starts that change minimum (\TheoryBasinChangedPct{}\% of the \TheoryBasinStarts{} starts that reach a minimum under both metrics) are filled.
  \textbf{d}, Euclidean Hessian eigenvalues against those of \(G^{-1/2} H G^{-1/2}\) at all \TheoryCritCount{} stationary points: every pair preserves sign.}
  \label{fig:theory}
\end{figure}

Figure~\ref{fig:theory} shows both effects on the
M\"{u}ller--Brown surface with the inverse distance to one anchor
as the chart \(p\). From one start, Euclidean steepest descent ends in the central
minimum and descent in the metric ends in the product minimum
(Fig.~\ref{fig:theory}a). All \(\TheoryCritCount{}\) stationary points keep
their Morse indices (\(\TheoryIndexMatched{}/\TheoryCritCount{}\);
Fig.~\ref{fig:theory}d), while the separatrices through the saddles rotate, and
\(\TheoryBasinChangedPct{}\)\% of the \(\TheoryBasinStarts{}\) starts on a
\(\TheoryBasinGrid{} \times \TheoryBasinGrid{}\) grid end in a different
minimum (Fig.~\ref{fig:theory}b,c).
A numerical check illustrates the proposition on molecules. Dense Jacobi
eigensolves on \SylvesterChecked{} converged transition structures of the
UMA-S-1.1 potential~\cite{woodUmaFamilyUniversal2025} give index 1 for
both the reduced and the whitened Hessian
(\(\SylvesterMatched{}/\SylvesterChecked{}\) index-1 matches;
Supplementary Fig.~2 and Supplementary Table~5). Metric whitening
\(G_{\lambda}^{-1/2} H_Z G_{\lambda}^{-1/2}\) of the reduced Hessian
\(H_Z = Z^{\top} H_E Z\) lowers the positive-subspace
condition number \(\kappa_+ = \mu_{\max}/\mu_{\min,+}\), the ratio of the
largest to the smallest positive Hessian eigenvalue \(\mu\), on the two
flexible polyatomic saddles (\(\SylDaRatio{}\times\) on 16-atom Diels--Alder,
\(\SylDaKEucl{} \to \SylDaKRiem{}\); \(\SylClaisenRatio{}\times\) on 14-atom
Claisen, \(\SylClaisenKEucl{} \to \SylClaisenKRiem{}\)). It also lowers
\(\kappa_+\) on vinyl alcohol (\(\SylVinylKEucl{} \to \SylVinylKRiem{}\)). On
\(\mathrm{H_2CO}\) the OAS weight clips, and the whitened Hessian is the
reduced one (\(\SylHtwoCoKEucl{} \to \SylHtwoCoKRiem{}\)). The Lanczos cost
does not follow \(\kappa_+\) alone, falling on two saddles and rising on one
(Supplementary Table~5).

\begin{figure}[t]
  \centering
  \includegraphics[width=\textwidth]{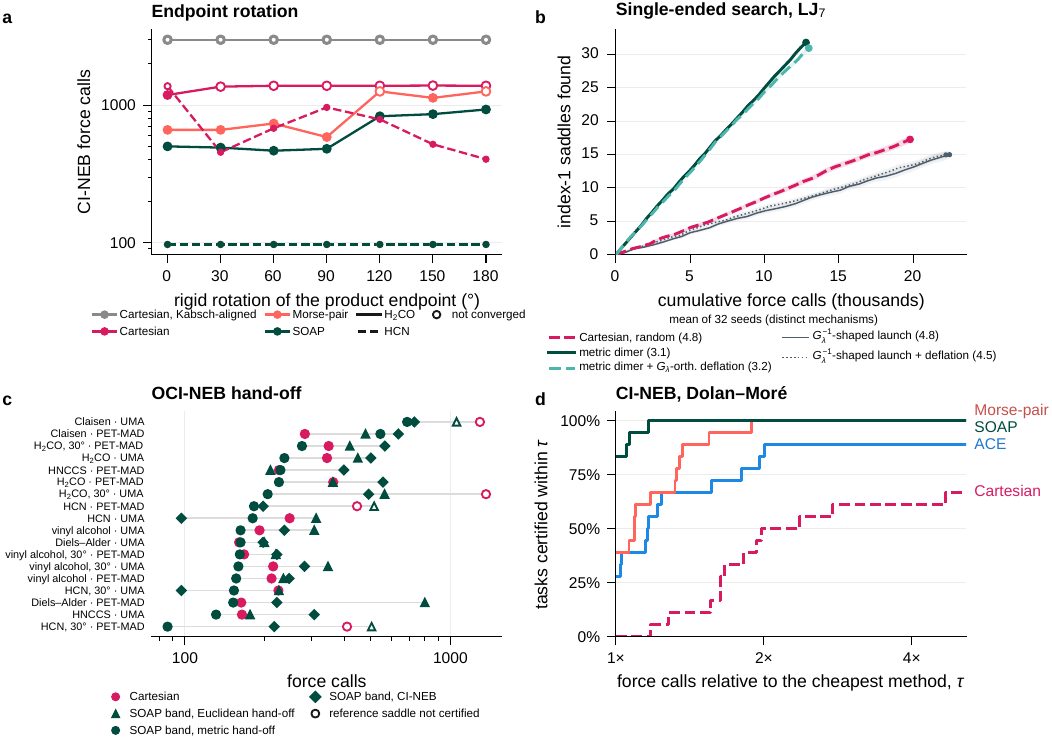}
  \caption{\textbf{One pullback metric across endpoint rotation, single-ended saddle search and double-ended bands.}
  Magenta, Euclidean Cartesian metric; teal, blue and coral, OAS descriptor pullback metrics (SOAP, ACE, Morse-pair) on UMA-S-1.1 and PET-MAD Baker tasks unless noted.
  \textbf{a}, CI-NEB force calls on UMA-S-1.1 \(\mathrm{H_2CO}\) (solid) and HCN (dashed) against a rigid rotation of the product endpoint; open markers are runs that spent the step budget, and grey is the Cartesian band after Kabsch alignment. The SOAP and Morse-pair curves coincide on HCN, where \(\rho_{\mathrm{OAS}} = 1\) (Methods).
  \textbf{b}, Index-1 saddles found from the \(\mathrm{LJ}_7\) \(D_{5\mathrm{h}}\) minimum against cumulative force calls: mean over \MsSeedCount{} paired seeds of \MsSeedLaunches{} launches each, with a band of one standard error. Magenta, Cartesian random launches; teal, the whitened dimer in the SOAP metric without (solid) and with (dashed) \(G_{\lambda}\)-orthogonalized deflation; thin grey, \(G_{\lambda}^{-1}\)-shaped launches followed by the Euclidean dimer, without (solid) and with (dotted) deflation (Methods). Brackets give the mean number of distinct mechanisms per seed; the Cartesian deflations appear in Supplementary Table~5.
  \textbf{c}, OCI-NEB force calls on each of the \OcinebSoapMetricTotal{} tasks for the Cartesian band and for the SOAP band with its switching tests taken in the Euclidean metric (triangles) and in the \(G_{\lambda}\) metric of the band (circles), with SOAP CI-NEB on the same task for reference (diamonds); a filled marker certifies the reference saddle of the task and an open one does not.
  \textbf{d}, Dolan--Mor\'e performance profile~\cite{dolanBenchmarkingOptimizationSoftware2002}: fraction of the \MlipCartTotal{} MLIP tasks on which a method reaches the certified concerted index-1 saddle within the factor on the horizontal axis of the fewest force calls spent on that task.}
  \label{fig:operations}
\end{figure}

Figure~\ref{fig:operations} collects three operations on molecular potential energy surfaces under
one metric, namely CI-NEB under a rigid rotation of one endpoint (a), single-ended search from the
\(\mathrm{LJ}_7\) \(D_{5\mathrm{h}}\) minimum (b), the OCI-NEB hand-off (c) and double-ended CI-NEB
(d). In double-ended
CI-NEB, the descriptor charts needed fewer calls than the Cartesian band on
\(\MlipRiemFewerCalls{}\) of \(\MlipRiemMatchedPairs{}\) matched comparisons,
and reached the certified concerted saddle on the tasks where the Cartesian
band reached the step budget, including the dissociated Claisen radical pair
(Fig.~\ref{fig:operations}d). The numbers for each panel follow below.

\subsection*{Scale-normalized conditioning and \(E(3)\) symmetry}

\begin{figure}[t]
  \centering
  \includegraphics[width=\textwidth]{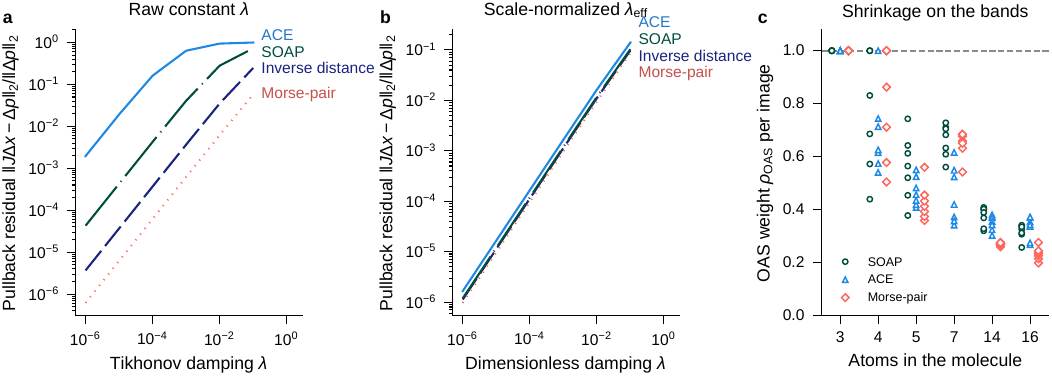}
  \caption{\textbf{Scale-normalized conditioning of the pullback and the shrinkage weight it takes on the bands.}
  \textbf{a}, Constant raw damping $\lambda$ disperses relative pullback residuals $\|J\Delta x - \Delta p\|_2 / \|\Delta p\|_2$ over more than three decades between SOAP, ACE, Morse-pair and inverse-distance Jacobians on HCN.
  \textbf{b}, Scale-normalized damping $\lambda_{\mathrm{eff}} = \lambda \|J_Z\|_F^2 / k_{\mathrm{free}}$ collapses all four charts onto one dimensionless conditioning curve.
  \textbf{c}, OAS weight \(\rho_{\mathrm{OAS}}\) on every image of the converged UMA-S-1.1 bands against the size of the molecule; the dashed line is the clip at 1, where the band takes its Euclidean limit.}
  \label{fig:pullback}
\end{figure}

A metric that serves every descriptor chart has to be insensitive to the scale
of the chart and \(E(3)\)-equivariant, with a ridge fixed in closed
form. For a differentiable chart
\(p:\mathbb{R}^{3N} \to \mathbb{R}^D\) with reduced Jacobian
\(J_Z \in \mathbb{R}^{D \times k_{\mathrm{free}}}\) on the constraint-free
subspace (Methods), pulling back a descriptor tangent \(\hat{\tau}_p\) solves
\((J_Z^{\top} J_Z + \lambda_{\mathrm{eff}} I)\Delta x = J_Z^{\top} \hat{\tau}_p\).
Because \(\|J_Z\|_F^2\) varies by a factor above \(10^{3}\) across SOAP,
ACE, Morse-pair and inverse-distance charts on HCN (Fig.~\ref{fig:pullback}a),
any fixed Tikhonov ridge either over-damps low-norm charts or under-regularizes
steep ones. Trace normalization
\(\lambda_{\mathrm{eff}} = \lambda \operatorname{tr}(J_Z^{\top} J_Z)/k_{\mathrm{free}}\)
collapses all four charts onto a single dimensionless conditioning curve
(Fig.~\ref{fig:pullback}b). OAS (equation~\eqref{eq:oas_shrinkage}) then selects the
shrinkage weight \(\rho_{\mathrm{OAS}}\) in closed form and returns the
Euclidean metric at \(\rho_{\mathrm{OAS}} = 1\). The normal equations and
projections are accumulated in 106-bit compensated double-double arithmetic
with the \texttt{rgsafemath}
library~\cite{dekkerFloatingpointTechniqueExtending1971,ogitaAccurateSumDot2005,rumpAccurateFloatingpointSummation2008,mullerHandbookFloatingPointArithmetic2018}.
No damped pullback solve failed in Cholesky factorization; the solves were not
repeated in IEEE double precision (\texttt{fp64}).

The cost of an analytic Jacobian has to remain small relative to an
electronic-structure calculation~\cite{certikHighorderFiniteElement2023} or a neural force call. On
periodic face-centered cubic (FCC) supercells up to \(N = 320\) atoms,
cell-linked neighbor lists keep single-thread SOAP, ACE and Steinhardt
evaluation \(O(N)\), and at \(N = 320\) SOAP with its Jacobian takes
\(\SoapThreeTwentyOverhead{}\times\) the evaluation time (Extended Data
Fig.~\ref{edfig:scaling} and Supplementary Section~1). The
worst elementwise discrepancy between analytic derivatives and central finite
differences is \num{\WorstFdJacErr}, and descriptors change by at
most \num{\WorstInvErr} under rigid \(E(3)\) motions and atomic
permutations (Supplementary Section~1).

With the Eckart-frame fold guard (equation~\eqref{eq:fold_guard}) and the
tangent-restricted spring (equation~\eqref{eq:natgrad_spring}), the band forces of
equation~\eqref{eq:band_force} are \(E(3)\)-equivariant: a rigid motion applied to any image rotates its force
with it. The test cases are a three-atom analytical model of the
\(\mathrm{HCN \leftrightarrow HNC}\) isomerization (Methods), homonuclear Wales
\(\mathrm{LJ}_7\)
(\(D_{5\mathrm{h}} \to C_{3\mathrm{v}}\))~\cite{walesEnergyLandscapes2003,gundeSOFIFindingPoint2024},
periodic \(\mathrm{Cu}(100)\) adatom diffusion, and two semiempirical
GFN2-xTB~\cite{bannwarthGFN2xTB2019} reactions,
\(\mathrm{HCN \leftrightarrow HNC}\) and vinyl alcohol \(\leftrightarrow\)
acetaldehyde (Extended Data Figs.~\ref{edfig:xtb_wbo} and
\ref{edfig:stats_small}, Extended Data Table~\ref{edtab:xtb}, Supplementary
Fig.~1, and Supplementary Table~2). The bands were optimized with both
L-BFGS~\cite{liuLimitedMemoryBFGS1989} and
FIRE~2.0~\cite{bitzekStructuralRelaxationMade2006,guenoleAssessmentOptimizationFast2020},
and each converged saddle was certified by a block-Lanczos Hessian with Eckart
projection~\cite{eckartSomeStudiesConcerning1935}.
All \(\XtbRiemCertified{}/\XtbRiemAll{}\) Riemannian GFN2-xTB runs reached a
certified index-1 saddle (Extended Data Fig.~\ref{edfig:xtb_wbo} shows the bond
orders along the converged bands), whereas the Cartesian band with global Kabsch
superposition~\cite{kabschSolutionBestRotation1976,kabschDiscussionSolutionBest1978}, one of several rigid alignment schemes~\cite{coutsiasUsingQuaternionsCalculate2004,theobaldRapidCalculationRMSDs2005,gundeIRAShapeMatching2021},
failed on every rotated endpoint pair.  Across all model
and GFN2-xTB
tasks, a hierarchical negative-binomial model fitted to the converged runs
(Methods; Extended Data Fig.~\ref{edfig:stats_small}) estimates fewer calls
for every chart. The ratios to the Cartesian band are
\(\NebSmallSoapCallsRatio{}\times\) for SOAP (95\% credible interval, CrI,
\([\NebSmallSoapCallsRatioLo{}, \NebSmallSoapCallsRatioHi{}]\)),
\(\NebSmallAceCallsRatio{}\times\)
\([\NebSmallAceCallsRatioLo{}, \NebSmallAceCallsRatioHi{}]\) for ACE, and
\(\NebSmallMorseCallsRatio{}\times\)
\([\NebSmallMorseCallsRatioLo{}, \NebSmallMorseCallsRatioHi{}]\) for
Morse-pair. The small task count leaves the SOAP success odds ratio wide
(\(\NebSmallSoapSuccOr{}\),
\([\NebSmallSoapSuccOrLo{}, \NebSmallSoapSuccOrHi{}]\)).

A \(0^\circ\)--\(180^\circ\) rigid endpoint rotation sweep on UMA-S-1.1 HCN and
\(\mathrm{H_2CO}\) (Fig.~\ref{fig:operations}a and
Supplementary Table~7) separates optimizer invariance from initial-path
artifacts. The SOAP band converges at
\(\RotSweepSoapConv{}/\RotSweepSoapTotal{}\) angle and molecule pairs and the
Morse-pair band at \(\RotSweepMorseConv{}/\RotSweepMorseTotal{}\), against
\(\RotSweepCartConv{}/\RotSweepCartTotal{}\) for Cartesian CI-NEB and
\(\RotSweepKabschConv{}/\RotSweepKabschTotal{}\) for Kabsch-aligned CI-NEB.
On \(\mathrm{H_2CO}\) the Cartesian band converges only at the unrotated
endpoint, in \RotSweepCartHtwoCoMinCalls{} calls, and the SOAP band converges
at every angle in \RotSweepSoapHtwoCoMinCalls{} to
\RotSweepSoapHtwoCoMaxCalls{} calls. On HCN the two charts take
\RotSweepSoapHcnMinCalls{} calls at every angle, because HCN has
\(\rho_{\mathrm{OAS}} = 1\) and both give one rotation-invariant band
(Methods), and the Cartesian band takes \RotSweepCartHcnMinCalls{} to
\RotSweepCartHcnMaxCalls{} calls where it converges. The Morse-pair band
fails on \(\mathrm{H_2CO}\) at
\(\RotHtwoCoMorseFailedAngles{}^\circ\), which is attributed to steric clashes
in the unaligned Euclidean IDPP guesses (Supplementary Section~7), and path
initialization still benefits from endpoint pre-alignment.
\subsection*{Bands, relaxation and single-ended saddle search}

The OAS pullback metric was tested on six reactions of the Baker
set~\cite{bakerLocationTransitionStates1996,bakerAlgorithmLocationTransition1986}
with two foundation machine-learned interatomic potentials
(MLIPs)~\cite{batznerE3equivariantGraphNeural2022,batatiaMaceHigherOrder2022,kalitaMachineLearningInteratomic2025,batatiaDesignSpaceE3equivariant2025,kovacsMACEOFF2025},
the equivariant UMA-S-1.1~\cite{woodUmaFamilyUniversal2025}
(its molecular task, \texttt{omol}, trained on the OMol25
dataset~\cite{levineOpenMolecules2025}) and the rotationally unconstrained
PET-MAD~\cite{mazitovPetmadLightweightUniversal2025}
(\texttt{PET-MAD~s~v1.5.0}, run through
Metatomic~\cite{bigiMetatensorMetatomicFoundational2025}). The
\MlipCartTotal{} foundation-MLIP tasks are nine per potential, the six
reactions plus HCN, \(\mathrm{H_2CO}\) and vinyl alcohol from endpoints rotated
by \(30^\circ\), and three charts per task give \MlipRiemTotal{} Riemannian
bands (Extended Data Table~\ref{edtab:mlip}, Extended Data
Fig.~\ref{edfig:stats_bands}, and Supplementary Table~1).

Across these tasks (\(\MlipTotalRuns{}\) runs), the OAS Riemannian bands
reached \(\MlipRiemConv{}/\MlipRiemTotal{}\) certified index-1 transition
structures (\(\MlipUmaRiemCertified{}/\MlipUmaRiemAll{}\) UMA-S-1.1,
\(\MlipMetaRiemConv{}/\MlipMetaRiemTotal{}\) PET-MAD). The two that did not
are the UMA-S-1.1 ACE bands of formaldehyde, at both endpoint orientations,
on which \(\rho_{\mathrm{OAS}}\) clips at interior images (Methods). Cartesian CI-NEB reached
the concerted saddle on \(\MlipCartConcertedConv{}/\MlipCartTotal{}\)
(\(\MlipCartConv{}/\MlipCartTotal{}\) converged overall), and Kabsch-aligned
CI-NEB converged on \(\MlipKabschConv{}/\MlipKabschTotal{}\)
(Fig.~\ref{fig:operations}d).
Leave-one-out cross-validation (LOO-CV) prefers the chart \(\times\) (scheme
\(+\) potential) model, where the scheme is CI-NEB, OCI-NEB or metric OCI-NEB, over main
effects (difference in expected log predictive density
\(\Delta\mathrm{ELPD} = \LooBandCallsMainDiff{} \pm \LooBandCallsMainSe{}\)).
A three-way interaction does not improve it
(\(\LooBandCallsFullDiff{} \pm \LooBandCallsFullSe{}\)). Averaged over tasks,
CI-NEB with SOAP uses \(\MlipSoapCiCallsRatio{}\times\) the Cartesian calls
(95\% CrI \([\MlipSoapCiCallsRatioLo{}, \MlipSoapCiCallsRatioHi{}]\);
\(\MlipSoapCiUmaCallsRatio{}\times\) on UMA-S-1.1,
\(\MlipSoapCiPetCallsRatio{}\times\) on PET-MAD), ACE
\(\MlipAceCiCallsRatio{}\times\)
\([\MlipAceCiCallsRatioLo{}, \MlipAceCiCallsRatioHi{}]\), and Morse-pair
\(\MlipMorseCiCallsRatio{}\times\)
\([\MlipMorseCiCallsRatioLo{}, \MlipMorseCiCallsRatioHi{}]\) (Extended Data
Fig.~\ref{edfig:stats_bands}). The marginal CI-NEB success probabilities on
UMA-S-1.1 (integrating over
the task random effects) are
\(\MlipSoapCiUmaSuccProb{}\)
\([\MlipSoapCiUmaSuccProbLo{}, \MlipSoapCiUmaSuccProbHi{}]\) for SOAP versus
\(\MlipCartCiUmaSuccProb{}\)
\([\MlipCartCiUmaSuccProbLo{}, \MlipCartCiUmaSuccProbHi{}]\) for Cartesian
(conditional odds ratio \(\MlipSoapCiSuccOr{}\),
\([\MlipSoapCiSuccOrLo{}, \MlipSoapCiSuccOrHi{}]\), \(P(<1)=\MlipSoapCiSuccPbelow{}\);
task-to-task standard deviation \(\sigma_u = \MlipSuccSigmaTask{}\)). The
interval excludes 1. With every SOAP band successful, the size of the odds
ratio is set largely by the prior, and the success comparison uses the raw
counts, \(\MlipRiemConv{}/\MlipRiemTotal{}\) against
\(\MlipCartConcertedConv{}/\MlipCartTotal{}\). The call ratios are fitted
to successful runs and exclude the failed Cartesian bands, which favors the
Cartesian band.

\begin{figure}[t]
  \centering
  \includegraphics[width=\textwidth]{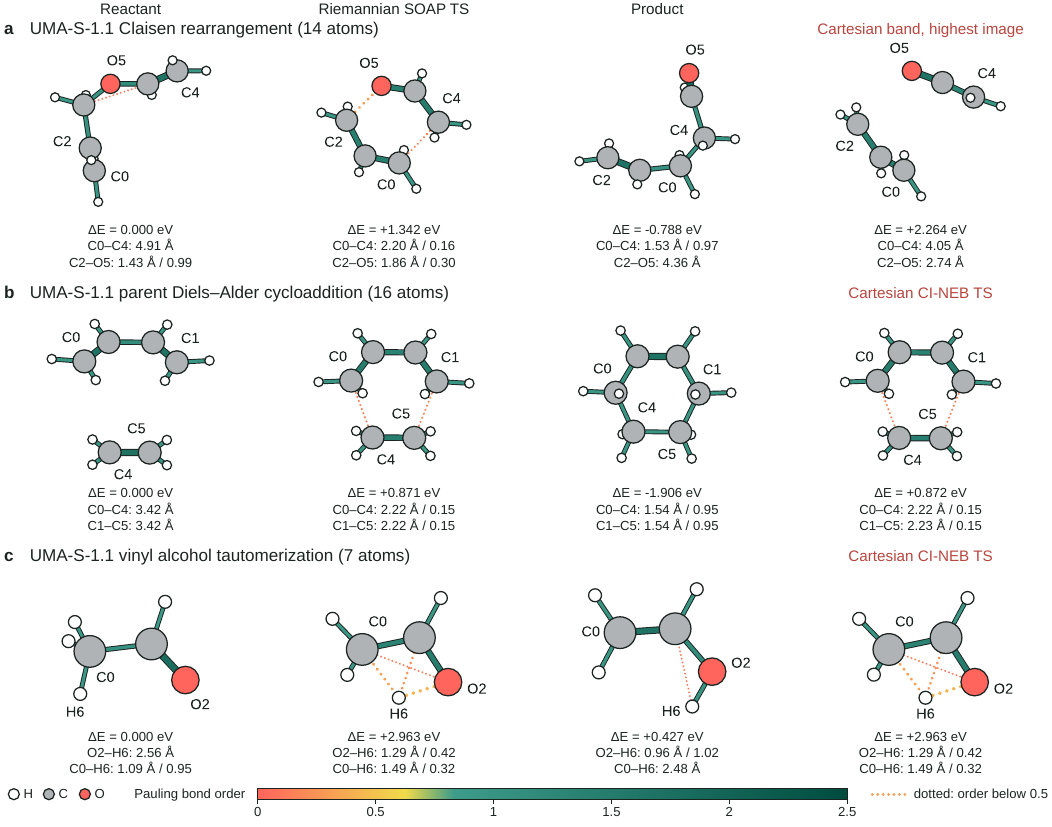}
  \caption{\textbf{Molecular Pauling bond-order atlas along converged Riemannian SOAP reaction paths on UMA-S-1.1.}
  Mass-weighted Kabsch-aligned heavy-atom frames trace concerted bond cleavage and formation across the certified index-1 transition structures for \textbf{a}, 14-atom Claisen [3,3]-sigmatropic rearrangement, \textbf{b}, 16-atom parent Diels--Alder [4+2] cycloaddition, and \textbf{c}, vinyl alcohol tautomerization. Columns are the reactant, the SOAP transition structure, the product and the highest image of the Cartesian band, which is the dissociated pair in \textbf{a} and the same transition structure in \textbf{b} and \textbf{c}. Each frame lists its energy and two forming or breaking distances with their bond orders.}
  \label{fig:mlip_bonding}
\end{figure}

\begin{figure}[t]
  \centering
  \includegraphics[width=\textwidth]{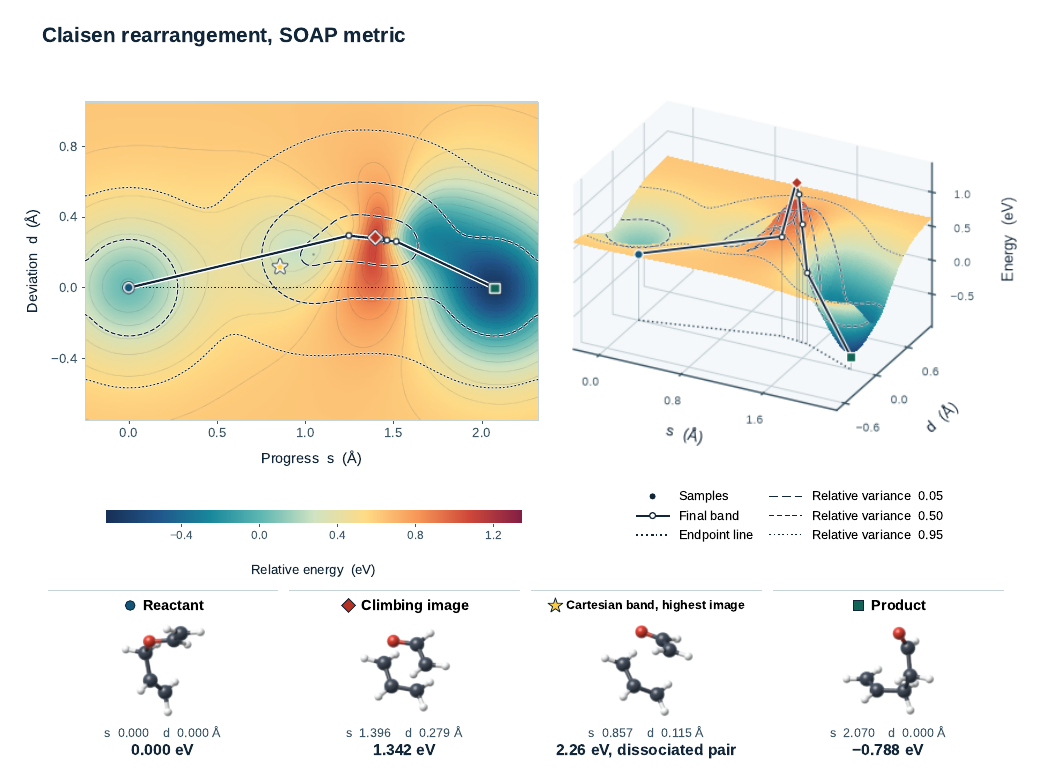}
  \includegraphics[width=\textwidth]{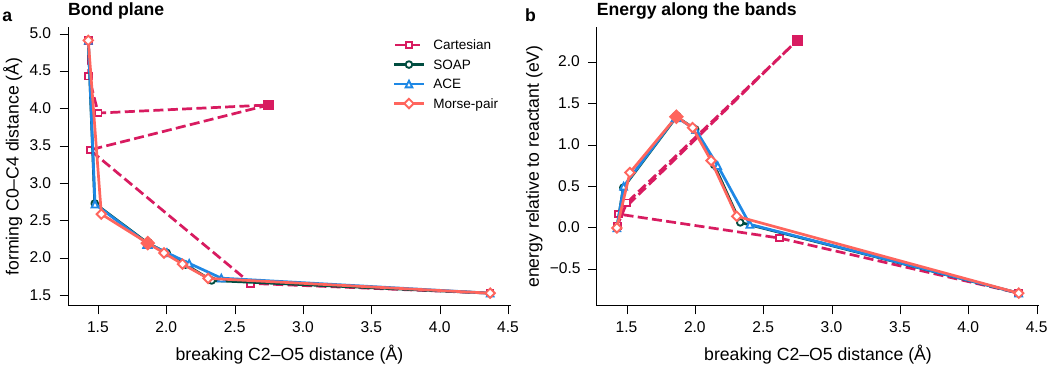}
  \caption{\textbf{The metric selects the concerted Claisen saddle on UMA-S-1.1.}
  Converged Riemannian SOAP band of the 14-atom Claisen rearrangement on the orthogonal deviation map of Goswami~\cite{goswamiTwoDimensionalRMSD2026}: reaction progress \(s\) and deviation \(d\) are RMSD distances from the two endpoints, rotated so that the endpoint line is the \(s\) axis. Left, plan view; right, the same field as an energy relief with the measured image energies drawn above it. The field is a gradient-enhanced Gaussian-process fit, here with a Mat\'ern kernel in place of the inverse multiquadric kernel of that work, to the energies and projected gradients of the images of the SOAP, ACE and Morse-pair CI-NEB bands and of the SOAP band of metric OCI-NEB (dots), all on the concerted pathway. The whole fitted surface is drawn, and dashed contours of its relative predictive variance mark where it extrapolates beyond the sampled images. The diamond is the climbing image, the IRC-connected concerted [3,3]-sigmatropic saddle at \UmaClaisenSoapBarrier{}\,eV that the SOAP, ACE and Morse-pair bands all reach. The star is the structure on which Cartesian CI-NEB stops from the same endpoints and initial path, the dissociated allyl--vinoxy radical pair at \UmaClaisenCartBarrier{}\,eV; it projects next to the concerted path and lies on a different sheet in the coordinates the projection drops, so no image of the Cartesian band enters the fit. Structures below the map share one camera and one length scale. Bottom row: \textbf{a}, the converged bands in the plane of the breaking C2--O5 and the forming C0--C4 distance, where the three Riemannian bands close C0--C4 as C2--O5 opens and the Cartesian band opens C2--O5 with C0--C4 near 4\,\AA{}; \textbf{b}, image energies against the C2--O5 distance. Filled markers are the highest image of each band. The parent Diels--Alder cycloaddition, where both metrics follow one path, is drawn on the same map in Fig.~\ref{fig:da_map}.}
  \label{fig:claisen_landscape}
\end{figure}

On the UMA-S-1.1 Claisen rearrangement, the Cartesian and the Riemannian bands
end on different structures. Figure~\ref{fig:mlip_bonding} renders the converged
Pauling bond-order trajectories across 14-atom Claisen [3,3], 16-atom
Diels--Alder [4+2], and vinyl alcohol, and Fig.~\ref{fig:claisen_landscape}
places the Claisen band and the Cartesian endpoint on one orthogonal deviation
map~\cite{goswamiTwoDimensionalRMSD2026} of root-mean-square deviation (RMSD) progress \(s\) and orthogonal deviation \(d\). The
SOAP, ACE and Morse-pair bands all reach the certified concerted
{[}3,3]-sigmatropic TS
(\(\Delta E^{\ddagger} = \ClaisenIrcSoapBarrier{}\,\mathrm{eV}\) on each chart,
\(\mathrm{C2\text{--}O5} = \ClaisenIrcOasCtwoOfive{}\,\text{\AA}\),
\(\mathrm{C0\text{--}C4} = \text{\ClaisenIrcOasCzeroCfour{}}\,\text{\AA}\);
PET-MAD \(\MetaClaisenBarrier{}\,\mathrm{eV}\)). Steepest-descent intrinsic
reaction coordinate (IRC)~\cite{fukuiFormulationReactionCoordinate1970}
integration connects all \(\ClaisenIrcOasConnectCount{}\) Riemannian saddles
to reactant and product (distance-matrix RMS
\(d_{\mathrm{R}} \le \ClaisenIrcOasMaxDr{}\,\text{\AA}\),
\(d_{\mathrm{P}} \le \ClaisenIrcOasMaxDp{}\,\text{\AA}\); Supplementary
Table~6). Cartesian
CI-NEB instead leaves the concerted valley and spends its step budget
(\(\UmaClaisenCartCalls{}\) calls) on a dissociated allyl--vinoxy radical pair
\(\UmaClaisenCartBarrier{}\,\mathrm{eV}\) above the reactant
(\(\mathrm{C2\text{--}O5} = \ClaisenIrcCartCtwoOfive{}\,\text{\AA}\),
\(\mathrm{C0\text{--}C4} = \ClaisenIrcCartCzeroCfour{}\,\text{\AA}\);
Fig.~\ref{fig:claisen_landscape}a). The
band meets its \(0.05\,\mathrm{eV/\text{\AA}}\) force tolerance only at the last
of its 250 steps, and the climbing image does not verify as a transition
structure of the rearrangement. Its lowest curvature is
\(\ClaisenIrcCartLam{}\,\mathrm{eV/\text{\AA}^2}\) against
\(\ClaisenIrcOasLam{}\,\mathrm{eV/\text{\AA}^2}\) or lower at the
concerted saddles, and steepest descent from it moves the energy by at most
\(\ClaisenIrcCartBranchSpanMeV{}\,\mathrm{meV}\) without reaching either
endpoint.

\begin{figure}[t]
  \centering
  \includegraphics[width=\textwidth]{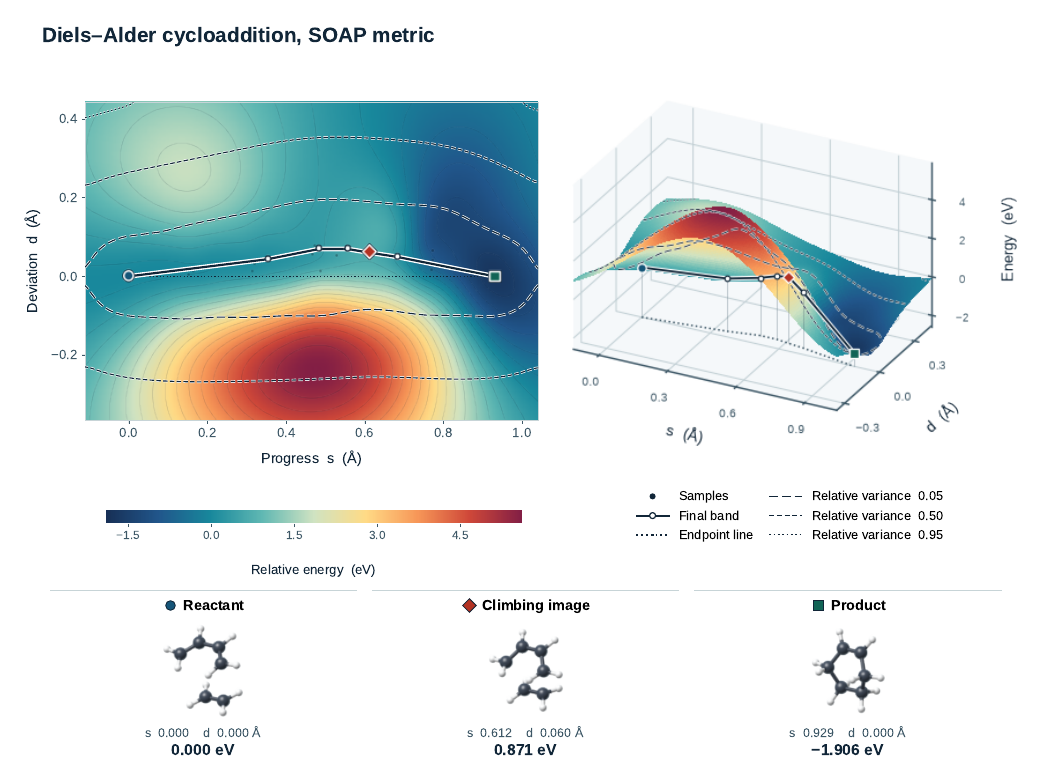}
  \caption{\textbf{Orthogonal deviation map of the parent Diels--Alder cycloaddition on UMA-S-1.1.}
  Converged Riemannian SOAP band of the 16-atom cycloaddition (\UmaDaBarrier{}\,eV), drawn as in Fig.~\ref{fig:claisen_landscape}. The Cartesian and Riemannian bands follow one path here, so every converged image enters the field, and the SOAP, ACE and Morse-pair bands use \(1/\UmaDaSoapCutRatio{}\), \(1/\UmaDaAceCutRatio{}\) and \(1/\UmaDaMorseCutRatio{}\) of the Cartesian evaluations.}
  \label{fig:da_map}
\end{figure}

The parent Diels--Alder cycloaddition is the complementary case. The
Cartesian and Riemannian bands follow the same concerted path to the same
saddle (\(\UmaDaBarrier{}\,\mathrm{eV}\); Fig.~\ref{fig:da_map}), and the
metric changes only the cost of reaching it. On UMA-S-1.1 the SOAP, ACE and
Morse-pair bands converge in \UmaDaSoapCalls{}, \UmaDaAceCalls{} and
\UmaDaMorseCalls{} force calls against \UmaDaCartCalls{} for the Cartesian
band, and on PET-MAD in \MetaDaSoapCalls{}, \MetaDaAceCalls{} and
\MetaDaMorseCalls{} against \MetaDaCartCalls{}. The soft approach of the two
fragments and the stiff bond rearrangement at the saddle then take steps of
comparable descriptor length, which the Cartesian band has to resolve through
its curvature memory.

Because \(G_{\lambda}\) enters a band through its tangent, fold guard and
spring (Methods), the band accepts established path
refinements~\cite{henkelmanImprovedTangentEstimate2000,asgeirssonNudgedElasticBand2021,trygubenkoDoublyNudgedElastic2004,makriPreconditioningNudgedElastic2019}. Across \TablImprovedTotal{}
MLIP reactions (Extended Data Fig.~\ref{edfig:tangent_ablation} and
Supplementary Table~3), the improved Henkelman--J\'{o}nsson tangent with
higher-endpoint energy-weighted springs
(\(\TablImprovedConv{}/\TablImprovedTotal{}\)) and Trygubenko--Wales doubly
nudged elastic band (DNEB)~\cite{trygubenkoDoublyNudgedElastic2004}
(\(\TablDnebConv{}/\TablDnebTotal{}\)) reach a certified saddle on every task.
The bisector and cubic-spline~\cite{makriPreconditioningNudgedElastic2019}
tangents use \(\TablBisectorCallsRatio{}\times\) and
\(\TablSplineCallsRatio{}\times\) the calls of the improved tangent.

OCI-NEB~\cite{goswamiOptimalClimbingImage2026} is an adaptive hybrid of the
band and minimum-mode following. Once the climbing image is stable and its
force falls below a threshold set relative to the initial path, the image
leaves the band and climbs along the lowest mode, and control returns to the
band after each excursion, early if the mode turns away from the path tangent
or the curvature turns positive. The alignment of mode and
tangent and the curvature along the mode are inner products, so on a
Riemannian band they depend on the metric in which they are taken. Taken in
the Euclidean metric, they send the image off the band early. The SOAP band
then certifies \(\OcinebSoapCert{}/\OcinebSoapTotal{}\) saddles and uses
\(\MlipSoapOciCallsRatio{}\times\) the calls of Cartesian OCI-NEB (95\% CrI
\([\MlipSoapOciCallsRatioLo{}, \MlipSoapOciCallsRatioHi{}]\)). With the climb
run in \(G_{\lambda}\)-orthonormal coordinates and the alignment taken in
\(G_{\lambda}\) (Methods), the published relative trigger factor and alignment tolerance
are kept, and an index-1 saddle is certified on all
\(\OcinebSoapMetricCert{}/\OcinebSoapMetricTotal{}\) SOAP searches, against
\(\OcinebCartCert{}/\OcinebCartTotal{}\) for Cartesian OCI-NEB, in
\(\MlipSoapMetricOciVsCiCallsRatio{}\times\)
\([\MlipSoapMetricOciVsCiCallsRatioLo{}, \MlipSoapMetricOciVsCiCallsRatioHi{}]\)
the calls of SOAP CI-NEB (Fig.~\ref{fig:operations}c). Against Cartesian
OCI-NEB the ratio is \(\MlipSoapMetricOciCallsRatio{}\times\)
\([\MlipSoapMetricOciCallsRatioLo{}, \MlipSoapMetricOciCallsRatioHi{}]\),
consistent with equal cost. The switch is adaptive: the force threshold is a fraction of the force of
the initial path and is updated after each excursion, and the alignment test
is a fixed cosine between mode and tangent. Both are scale-free. The metric
moves no stationary point (Proposition~1), so the same tests, read in the
metric of the band, need no retuning. On the UMA-S-1.1
Claisen rearrangement, Cartesian OCI-NEB and the Euclidean tests end in
the dissociated region, and the metric tests certify the concerted
saddle on all three charts (Supplementary Section~5).

Across \RgminDataEuclRuns{} foundation-MLIP Baker
relaxation tasks (\RgminRunsTotal{} runs across \RgminSolversTotal{} solvers;
Supplementary Fig.~5,
Supplementary Table~4), every OAS manifold (\texttt{DescriptorManifold}) and
Oren--Luenberger preconditioned (\texttt{DescriptorPrecon})
solver~\cite{absilOptimizationAlgorithmsMatrix2008,boumalIntroductionOptimizationSmooth2023,schaeferStabilizedQuasinewtonOptimization2015,orenSelfscalingVariableMetric1974}
converged on every task (\(\RgminMorseManifoldConv{}/\RgminMorseManifoldTotal{}\)
Morse manifold, \(\RgminMorsePreconConv{}/\RgminMorsePreconTotal{}\) Morse
preconditioned, \(\RgminSoapManifoldConv{}/\RgminSoapManifoldTotal{}\) SOAP
manifold, \(\RgminSoapPreconConv{}/\RgminSoapPreconTotal{}\) SOAP
preconditioned). Lindh model-Hessian
preconditioning~\cite{lindhUseHessianModel1995,packwoodUniversalPreconditioner2016}
stalled on the UMA-S-1.1 Claisen reactant and uses \(\RgminLindhCallsRatio{}\times\) the
Euclidean evaluations. The evaluation counts of the metric solvers are
consistent with those of Euclidean L-BFGS (Supplementary Section~6). Close to
a minimum the limited-memory curvature estimate sets the step, and the metric
only fixes the first few. What the metric changes is the basin. On
\RgminSoapOtherMinTasks{} of the \RgminSoapManifoldTotal{} SOAP tasks the
descent leaves the starting basin and ends in another minimum of \(E\), which
is the freedom that Proposition~1 leaves open.

In off-lattice aKMC~\cite{henkelmanLongTimeScale2001,olsenComparisonMethodsFinding2004}
escapes from the \(\mathrm{LJ}_7\) \(D_{5\mathrm{h}}\) minimum
(\MsSeedLaunches{} minimum-mode searches per launch policy across
\MsSeedCount{} paired random seeds; Methods and Supplementary Table~5),
isotropic Cartesian
launches average \(\MsSeedCartHits{}\) index-1 hits and
\(\MsSeedCartUnique{}\) distinct mechanisms in \(\MsSeedCartCalls{}\) force
calls. The \MsSeedCount{}-seed means are in Fig.~\ref{fig:operations}b and one
representative seed in Supplementary Fig.~2.

Running the dimer in the metric raises the yield at the same budget of
\MsSeedEuclIters{} iterations. The coordinates are whitened as
\(y = L^{\top}(x - x_0)\), with \(G = G_{\lambda}(x_0) = L L^{\top}\) fixed
at the minimum \(x_0\). Lanczos solves \(H v = \mu G v\), and the step limits
are mapped from the Cartesian ones. This search finds \(\MsSeedMdimHits{}\)
index-1 saddles per \MsSeedLaunches{} launches (paired shift
\(\MsSeedMdimHitDiff{} \pm \MsSeedMdimHitDiffSe{}\), more on
\(\MsSeedMdimHitWins{}/\MsSeedCount{}\) seeds) at \(\MsSeedMdimCalls{}\) force
calls (\(\MsSeedMdimCallsDiff{}\) relative to Cartesian), and
\(\MsSeedMdimDeflHits{}\) with \(G\)-orthogonal deflation.

The gain comes from the search and not from the launch. Whitening makes the
curvature scales of the soft and stiff modes comparable, so the dimer rotation
and the step limits act on a better-conditioned eigenproblem at every
iteration. Shaping only the launch direction by \(G_{\lambda}^{-1}\), with the
search left to the Euclidean dimer, does not raise the yield, and neither does
deflation (Supplementary Section~6). The metric search also returns to the
same low-barrier mechanisms more often, and it finds fewer distinct mechanisms
per seed than isotropic Cartesian launches. An event catalog that needs
coverage would combine the two.

\FloatBarrier
\section*{Discussion}

The pullback metric is built from the descriptor value and its analytic
Jacobian alone. SOAP, ACE and pairwise charts enter through these two calls,
and a learned invariant latent with an analytic Jacobian can enter the same
way. For each of them
\(\hat{G}_{\mathrm{OAS}}(x)\) is invariant to the scale of the descriptor, is
\(E(3)\)-equivariant because \(J(Rx + t) = J(x)R^{\top}\), and is the Euclidean
metric at \(\rho_{\mathrm{OAS}} = 1\). The ridge follows in closed form from
\(\operatorname{tr}A\), \(\operatorname{tr}A^2\), \(k_{\mathrm{free}}\) and
the sample count \(n_{\mathrm{s}}\), and no ridge is fitted per system.

By Proposition~1, a strictly positive-definite metric preserves every
stationary point, barrier height and Morse index. Saddles found in any chart
therefore enter HTST and aKMC event catalogs unchanged. The basins follow
the metric. Its anisotropy rotates the steepest-descent separatrices, and a search
started from the same point may end at a different saddle. On UMA-S-1.1
Claisen the Riemannian bands stay on the IRC-connected concerted [3,3]
saddle, while the Cartesian band spends its step budget on a dissociated
radical pair. In relaxation the SOAP manifold solver needs
\RgminSoapSameMinEvals{} evaluations against \RgminEuclSameMinEvals{} on the
\RgminSoapSameMinTasks{} tasks where both reach the same minimum, and ends in
a different minimum on the other \RgminSoapOtherMinTasks{}.

Descriptors pooled over atoms may lose Jacobian rank on homonuclear clusters,
because descriptors of low body order are
incomplete~\cite{pozdnyakovIncompletenessAtomicStructure2020} and completeness returns only as the body order grows~\cite{dussonAtomicClusterExpansion2022}.
The defaults are therefore per-atom charts and energy-checked mechanism
deflation (Methods).
Band forces are \(E(3)\)-equivariant, but unaligned Euclidean IDPP guesses may
still clash at large endpoint rotations, and endpoint pre-alignment remains
necessary. Gaussian-process-accelerated
searches in
\texttt{GPRidge}~\cite{goswamiGPRidgeGaussianprocess2026,goswamiGPRidgeReproductionArchive}
with adaptive pruning~\cite{goswamiAdaptivePruningIncreased2026} place inverse pair
distances in the covariance. The pullback metric gives that covariance the
same form for any differentiable descriptor; the surrogate is outside the
scope here.

With a ridge fixed in closed form, Riemannian CI-NEB reached
\MlipRiemConv{}/\MlipRiemTotal{} certified index-1 saddles on two foundation
potentials, against \MlipCartConcertedConv{}/\MlipCartTotal{} concerted saddles
for Cartesian CI-NEB. The bands used \(\MlipSoapCiCallsRatio{}\times\) (SOAP) to
\(\MlipAceCiCallsRatio{}\times\) (ACE) the Cartesian
force calls. With its hand-off measured in the metric of the band, OCI-NEB
certified \OcinebSoapMetricCert{}/\OcinebSoapMetricTotal{} saddles in
\(\MlipSoapMetricOciVsCiCallsRatio{}\times\) the calls of SOAP CI-NEB. The same pullback form, a descriptor Jacobian and a ridge, served
relaxation and multi-saddle search, and
\(\rho_{\mathrm{OAS}} = 1\) returns the Euclidean metric in the relaxation
solvers and in the band.
\section*{Methods}

\subsection*{Notation}

Each symbol keeps one meaning in the main text and the Supplementary
Information. The chart is \(p\), with Jacobian \(J\), reduced Jacobian
\(J_Z\) and Gram matrix \(A = J_Z^{\top} J_Z\). The ridge metric is
\(G_{\lambda} = A + \lambda_{\mathrm{eff}} I\), its OAS form with unit mean
eigenvalue is \(\hat{G}_{\mathrm{OAS}}\), and \(G\) without a subscript is any
symmetric positive-definite metric on the reduced space. The letter
\(\lambda\) is kept for ridges (\(\lambda\), \(\lambda_{\mathrm{eff}}\),
\(\lambda_{\mathrm{OAS}}\)), and Hessian eigenvalues
are written \(\mu\), with \(\mu_0\) the lowest. The shrinkage weight is
\(\rho_{\mathrm{OAS}}\), tangents are \(\hat{\tau}\) with a subscript, and
\(k_{\mathrm{free}}\) is the dimension of the reduced space. Spring constants
are \(k^{\mathrm{sp}}_i\).
\subsection*{Scale-normalized pullback metric and tangent-restricted spring}

Let \(x \in \mathbb{R}^{3N}\) denote the Cartesian coordinates of \(N\) atoms
and let \(p:\mathbb{R}^{3N}\to\mathbb{R}^D\) denote a smooth structural
descriptor of dimension \(D\) with analytic Jacobian
\(J(x) = \partial p / \partial x \in \mathbb{R}^{D\times 3N}\). We let
\(Z \in \mathbb{R}^{3N\times k_{\mathrm{free}}}\) denote an orthonormal basis
for the constraint-free subspace. Without frozen atoms this subspace is
orthogonal to rigid-body translations and rotations, so
\(k_{\mathrm{free}} = 3N - 5\) for linear molecules, \(3N - 6\) for nonlinear
molecules and \(3N - 3\) for periodic cells. With frozen atoms, as on the
\(\mathrm{Cu}(100)\) slab, the frozen coordinates are removed, no rigid-body
mode is projected out, and \(k_{\mathrm{free}}\) is the number of unfrozen
coordinates.
Because the descriptors are invariant under rigid motions,
\(J\) vanishes along them and \(J^{\top}\) maps into this subspace. With the
reduced Jacobian \(J_Z = J Z\), assembled once per configuration by one
routine that the band and the relaxation solvers share, we define the
scale-normalized pullback metric as
\begin{equation}
  G_{\lambda}(x) = J_Z^{\top} J_Z + \lambda_{\mathrm{eff}} I_{k_{\mathrm{free}}},
  \qquad
  \lambda_{\mathrm{eff}} = \lambda\,\frac{\|J_Z\|_F^2}{k_{\mathrm{free}}},
  \label{eq:metric}
\end{equation}
where the dimensionless ridge \(\lambda > 0\) yields \(\lambda_{\mathrm{eff}} > 0\)
and \(G_{\lambda}(x) \succ 0\) whenever \(\|J_Z\|_F > 0\). By default,
OAS~\cite{chenShrinkageAlgorithmsMmse2010}
sets the ridge in closed form from \(A = J_Z^{\top} J_Z\) across the
\(n_{\mathrm{act}}\) active descriptor rows, the rows of \(J_Z\) whose squared
norm exceeds \(\varepsilon_{\mathrm{mach}}\operatorname{tr}(A)/k_{\mathrm{free}}\).
These rows are not independent
samples. In a free cell an invariant descriptor of \(N\) atoms is a function
of the \(N(N-1)/2\) interatomic distances, so every row of \(J\) is a
combination of that many distance gradients. With \(F\) frozen atoms the
\(F(F-1)/2\) distances between them do not change, and the sample count is
\(n_{\mathrm{s}} = \min\bigl(n_{\mathrm{act}},\, N(N-1)/2 - F(F-1)/2\bigr)\). A periodic
cell has no finite distance list and keeps \(n_{\mathrm{s}} = n_{\mathrm{act}}\).
A pairwise chart has at most \(N(N-1)/2\) rows and is unchanged by the cap.
OAS serves here as a rule for the shrinkage weight
rather than as a covariance estimate:
\begin{equation}
\begin{gathered}
  \rho_{\mathrm{OAS}} = \operatorname{clip}\!\left(
    \frac{(1 - 2/k_{\mathrm{free}})\operatorname{tr}(A^2) + (\operatorname{tr} A)^2}
         {(n_{\mathrm{s}} + 1 - 2/k_{\mathrm{free}})\bigl(\operatorname{tr}(A^2) - (\operatorname{tr} A)^2 / k_{\mathrm{free}}\bigr)},\;
    \varepsilon_{\mathrm{mach}},\; 1
  \right), \\
  \hat{G}_{\mathrm{OAS}}(x) = (1 - \rho_{\mathrm{OAS}})\,\frac{k_{\mathrm{free}}\,A}{\operatorname{tr}(A)} + \rho_{\mathrm{OAS}}\,I_{k_{\mathrm{free}}},
\end{gathered}
  \label{eq:oas_shrinkage}
\end{equation}
where \(\rho_{\mathrm{OAS}}\) is set directly to \(1\) (giving
\(\hat{G}_{\mathrm{OAS}}(x) = I_{k_{\mathrm{free}}}\)) whenever
\(\operatorname{tr}(A) = 0\) or the isotropic excess
\(\operatorname{tr}(A^2) - (\operatorname{tr} A)^2/k_{\mathrm{free}}\) lies
within floating-point precision of zero. This convex combination is positive
definite everywhere, including at the fallback
\(\hat{G}_{\mathrm{OAS}}(0) = I_{k_{\mathrm{free}}}\). For any
\(A \neq 0\) it is smooth in \(\rho_{\mathrm{OAS}} \in [\varepsilon_{\mathrm{mach}}, 1]\)
and scale-invariant, \(\hat{G}_{\mathrm{OAS}}(cA) = \hat{G}_{\mathrm{OAS}}(A)\)
for \(c > 0\). A non-constant degree-zero map on the
positive-semidefinite cone cannot be continuous at \(0\), and smoothness
therefore holds on the regular domain \(\|J_Z(x)\|_F > 0\). The trace is
\(\operatorname{tr}(\hat{G}_{\mathrm{OAS}}) = k_{\mathrm{free}}\),
and quasi-Newton step lengths remain commensurate with Euclidean coordinates.
As \(\rho_{\mathrm{OAS}} \to 1\) the metric tends to the identity. For
\(\rho_{\mathrm{OAS}} < 1\) it coincides with equation~\eqref{eq:metric} at
dimensionless ridge \(\lambda_{\mathrm{OAS}} = \rho_{\mathrm{OAS}} / (1 - \rho_{\mathrm{OAS}})\)
up to the positive scalar factor \((1-\rho_{\mathrm{OAS}})/(\operatorname{tr}(A)/k_{\mathrm{free}})\). In
the relaxation library \texttt{rgmin}~\cite{goswamiRgmin2026}, the metric acts
on all \(3N\) coordinates as
\(P = I_{3N} + Z(\hat{G}_{\mathrm{OAS}} - I_{k_{\mathrm{free}}})Z^{\top}\),
which has unit eigenvalues on the rigid-body modes. The L-BFGS initial inverse
Hessian at iteration \(k\) is \(\gamma_k P^{-1}\) with the metric-whitened
Oren--Luenberger
scaling~\cite{orenSelfscalingVariableMetric1974}
\(\gamma_k = (s_k^{\top} y_k) / (y_k^{\top} P^{-1} y_k)\), where
\(s_k = x_{k+1} - x_k\) and \(y_k = \nabla E(x_{k+1}) - \nabla E(x_k)\) are the
most recent stored pair. The metric is rebuilt when an atom has moved by more
than \(r_{\mathrm{nn}}/2\) since the last build, where \(r_{\mathrm{nn}}\) is
the median nearest-neighbor distance. These two rules replace hand-set step
and refresh thresholds. Dense assembly of \(A\) costs
\(O(D\,k_{\mathrm{free}}^2)\) and its Cholesky factorization
\(O(k_{\mathrm{free}}^3)\) per configuration, so the metric scales cubically
with system size although the descriptor evaluation is linear.

For a band of \(N_{\mathrm{im}}\) images, we form at each interior image
\(i \in \{1,\dots,N_{\mathrm{im}}-2\}\) the
Henkelman--J\'{o}nsson improved tangent
\(\hat{\tau}_p\)~\cite{henkelmanImprovedTangentEstimate2000} in descriptor
space from adjacent forward and backward chords \(\Delta p_+ = p_{i+1}-p_i\)
and \(\Delta p_- = p_i-p_{i-1}\). One Cholesky solve of \(G_{\lambda}\) maps
that tangent back to atomic displacements,
\(\Delta x_{\mathrm{tan}} = Z G_{\lambda}^{-1} J_Z^{\top} \hat{\tau}_p\). No
jitter is added to \(G_{\lambda}\). Only if the factorization fails is the
diagonal shifted by
\(10^{e}\max(\sqrt{\varepsilon_{\mathrm{mach}}}\operatorname{tr}(A)/k_{\mathrm{free}}, \lambda_{\mathrm{eff}})\)
for \(e = 0, 1, \dots, 9\) until it succeeds. We normalize the displacement to
\(\hat{\tau}_{\mathrm{pb}} = \Delta x_{\mathrm{tan}} / \|\Delta x_{\mathrm{tan}}\|_2\)
whenever \(\|\Delta x_{\mathrm{tan}}\|_2 > 0\) (otherwise the regularity
guard below sets \(w = 0\) and falls back directly to
\(\hat{\tau}_{\mathrm{int}}\)).
We assemble the unweighted Gram matrix \(A = J_Z^{\top} J_Z\), Frobenius scale
\(\|J_Z\|_F^2\), arc lengths and tangent projections in compensated
double-double SIMD arithmetic
(\texttt{rgsafemath})~\cite{ogitaAccurateSumDot2005,rumpAccurateFloatingpointSummation2008,highamAccuracyStabilityNumerical2002,mullerHandbookFloatingPointArithmetic2018}
to prevent cancellation across disparate chart norms.

As in standard Cartesian NEB, perpendicular spring components are discarded to
prevent corner-cutting, and only a parallel spacing force along the unit
path tangent \(\hat{\tau}_r\) remains. Let \(k^{\mathrm{sp}}_i\) denote the
energy-weighted spring constant on segment
\((i, i+1)\)~\cite{asgeirssonNudgedElasticBand2021}.
Under the collinear-chord approximation along \(\hat{\tau}_r\), the scalar
directional spring force has covariant magnitude
\((k^{\mathrm{sp}}_i\|p_{i+1}-p_i\|_2 - k^{\mathrm{sp}}_{i-1}\|p_i-p_{i-1}\|_2)\|J_i\hat{\tau}_r\|_2\),
where \(J_i = J(x_i)\), and the 1D tangent restriction of \(G_{\lambda}(x_i)\)
has metric component \(G_{\tau\tau} = \|J_i\hat{\tau}_r\|_2^2 + \lambda_{\mathrm{eff}}\).
Scaling the covariant parallel force by \(G_{\tau\tau}^{-1}\) defines the
tangent-restricted spring (a 1D natural-gradient
projection~\cite{amariNaturalGradientWorks1998,boumalIntroductionOptimizationSmooth2023}
restricted to \(\operatorname{span}\{\hat{\tau}_r\}\), rather than the
full-space gradient of a spring potential):
\begin{equation}
  \mathbf{F}_i^{\mathrm{spring}}
  = \frac{\|J_i \hat{\tau}_r\|_2}{\|J_i \hat{\tau}_r\|_2^2 + \lambda_{\mathrm{eff}}}
    \bigl(k^{\mathrm{sp}}_i \|p_{i+1} - p_i\|_2 - k^{\mathrm{sp}}_{i-1} \|p_i - p_{i-1}\|_2\bigr)\hat{\tau}_r.
  \label{eq:natgrad_spring}
\end{equation}
Three limiting cases check equation~\eqref{eq:natgrad_spring}. Rescaling the
descriptor by any positive constant \(c\) leaves
\(\mathbf{F}_i^{\mathrm{spring}}\) invariant because \(\|J_i\hat{\tau}_r\|_2\)
and the chord lengths scale linearly with \(c\) while
\(\lambda_{\mathrm{eff}}\) scales quadratically. Choosing identity coordinates \(p(x) = x\) with \(\lambda \to 0\)
recovers standard Cartesian NEB, and at symmetry folds where
\(\|J_i\hat{\tau}_r\|_2\) vanishes, the prefactor approaches zero smoothly
rather than diverging. Under OAS,
\(\lambda_{\mathrm{eff}} = \lambda_{\mathrm{OAS}}\operatorname{tr}(A)/k_{\mathrm{free}}\)
in both the pullback solve and the spring. At full shrinkage,
\(\rho_{\mathrm{OAS}} = 1\), the estimator is
\(\hat{G}_{\mathrm{OAS}} = \mu I\) with
\(\mu = \operatorname{tr}(A)/k_{\mathrm{free}}\), and the band takes that
limit of the ridge form: the pullback solve keeps the finite ridge \(\mu\),
and the descriptor spring and the descriptor weight of the tangent vanish.
The band rule is therefore continuous across \(\rho_{\mathrm{OAS}} = 1\),
and a clipped image moves in the Euclidean metric along the chord with the
rigid modes removed.

The metric enters the band in three places, the pulled-back tangent, the
regularity weight of the fold guard below, and the scalar spring prefactor
(Extended Data Table~\ref{edtab:metric_entry}). With the guarded unit tangent \(\hat{\tau}_r\) and the Cartesian force
\(\mathbf{F}_i = -\nabla E(x_i)\), an interior image is driven by
\begin{equation}
  \mathbf{F}_i^{\mathrm{NEB}}
  = \mathbf{F}_i - (\mathbf{F}_i\cdot\hat{\tau}_r)\,\hat{\tau}_r + \mathbf{F}_i^{\mathrm{spring}},
  \label{eq:band_force}
\end{equation}
and the climbing image, the interior image of highest energy once the maximum
force falls below \(1\,\mathrm{eV/\text{\AA}}\), by
\(\mathbf{F}_i - 2(\mathbf{F}_i\cdot\hat{\tau}_r)\,\hat{\tau}_r\) with no
spring. Both projections use the Euclidean dot product, and the force is not
multiplied by \(G_{\lambda}^{-1}\). All interior images advance together in
Cartesian coordinates under L-BFGS without a line search, with a per-atom
displacement cap of \(0.08\,\text{\AA}\) per step. No retraction or geodesic
step is taken. At
convergence \(\nabla E(x_i) \parallel \hat{\tau}_r\) on every interior image
and \(\nabla E = 0\) on the climbing image, because
\(I - 2\hat{\tau}_r\hat{\tau}_r^{\top}\) is orthogonal. The saddle is therefore
a stationary point of \(E\) for any tangent. The
remaining images lie, to first order in the chord length, on the
steepest-descent curve of the metric \(A(A + \lambda_{\mathrm{eff}} I)^{-1}\),
which tends to the Cartesian minimum-energy path as
\(\lambda_{\mathrm{eff}} \to 0\). The path, unlike the saddle, depends on the
chart and the ridge. The construction enters an existing NEB code through the
tangent, the fold guard and the spring. In the relaxation
solvers of \texttt{rgmin}, \(\hat{G}_{\mathrm{OAS}}^{-1}\) acts on the gradient
directly.
\subsection*{Symmetry-fold singularity and Eckart-frame regularity guard}

At any symmetric or homonuclear transition structure \(x_{\mathrm{TS}}\) where
\(p(x_{\mathrm{TS}}+\xi) = p(x_{\mathrm{TS}}-\xi)\) for a small displacement
\(\xi\) along the reaction coordinate, adjacent descriptor chords satisfy
\(\Delta p_+ \approx -\Delta p_-\). This produces a hairpin fold,
\(\cos\theta_{\mathrm{fold}} = \Delta p_+ \cdot \Delta p_- / (\|\Delta p_+\|\|\Delta p_-\|) \to -1\),
whose finite-difference chord points along normal curvature orthogonal to the
reaction coordinate. The guard below prevents this fold collapse without adding
rigid-body drift or breaking invariance under endpoint rotations. For isolated
systems we Kabsch-align the neighboring images \(x_{i\pm 1}\) onto
\(x_i\) and form the internal chords. Projecting out the orthonormalized
infinitesimal rigid translation and rotation modes about the image centroid, the
unit-mass form of the Eckart conditions~\cite{eckartSomeStudiesConcerning1935}, gives
an \(E(3)\)-equivariant internal configuration tangent \(\hat{\tau}_{\mathrm{int}}\).
We then blend the two tangents through an algebraic regularity
weight combining three factors. The first is the chord fold angle. The second
is the Tikhonov signal fraction
\(\phi_{\mathrm{Tik}} = \|J_i \hat{\tau}_{\mathrm{pb}}\|_2^2 / (\|J_i \hat{\tau}_{\mathrm{pb}}\|_2^2 + \lambda_{\mathrm{eff}})\),
the share of the tangent-restricted metric \(G_{\tau\tau}\) that comes from the
descriptor and not from the ridge. The third is the alignment overlap
\(\psi_{\mathrm{align}} = (\hat{\tau}_{\mathrm{pb}}\cdot\hat{\tau}_{\mathrm{int}})^2\),
the squared cosine of the angle between the pulled-back and the internal
tangent. The blended tangent is
\begin{equation}
  \tilde{\tau}_r = w\,\operatorname{sgn}(\hat{\tau}_{\mathrm{pb}}\cdot\hat{\tau}_{\mathrm{int}})\,\hat{\tau}_{\mathrm{pb}} + (1-w)\,\hat{\tau}_{\mathrm{int}},
  \qquad
  w = \operatorname{clip}\!\bigl(1 + \cos\theta_{\mathrm{fold}},\, 0,\, 1\bigr)
      \cdot \operatorname{clip}\!\bigl(2\phi_{\mathrm{Tik}},\, 0,\, 1\bigr)
      \cdot \operatorname{clip}\!\bigl(2\psi_{\mathrm{align}},\, 0,\, 1\bigr),
  \label{eq:fold_guard}
\end{equation}
followed by unit normalization
\(\hat{\tau}_r = \tilde{\tau}_r / \|\tilde{\tau}_r\|_2\). At all regular path
points (\(\cos\theta_{\mathrm{fold}} \ge 0\), \(\phi_{\mathrm{Tik}} \ge \tfrac{1}{2}\)
and \(\psi_{\mathrm{align}} \ge \tfrac{1}{2}\)), the weight equals
unity and retains the pure Riemannian pullback tangent. At
hairpin folds or transverse collapse, the weight drops continuously to zero and
hands off to \(\hat{\tau}_{\mathrm{int}}\). The weight is also set to zero
whenever either chord vanishes or \(\|\Delta x_{\mathrm{tan}}\|_2 = 0\). The
breakpoints at \(0\) and
\(\tfrac{1}{2}\) are fixed and were not tuned on any benchmark.
\subsection*{Proposition 1 on stationary points and Morse indices}

Let \(E:\mathbb{R}^{3N}\to\mathbb{R}\) be twice continuously differentiable
and invariant under the rigid motions removed by \(Z\). Let \(x^*\) have a
neighborhood on which \(k_{\mathrm{free}}\) is constant, write
\(v_Z(x) = Z^{\top}\nabla E(x) \in \mathbb{R}^{k_{\mathrm{free}}}\) and
\(H_Z(x) = Z^{\top} \nabla^2 E(x)\, Z \in \mathbb{R}^{k_{\mathrm{free}} \times k_{\mathrm{free}}}\)
for the reduced Euclidean gradient and Hessian, and let
\(G(x) \in \mathbb{R}^{k_{\mathrm{free}} \times k_{\mathrm{free}}}\) be symmetric
positive definite at each \(x\). No continuity of \(x \mapsto G(x)\) is
assumed. Then:
\begin{enumerate}
  \item \emph{Coincident critical sets.} The reduced Riemannian gradient
    $\operatorname{grad}_{G} E(x) = G(x)^{-1} v_Z(x)$ vanishes if and only if
    $v_Z(x) = 0$, which by the invariance of $E$ holds if and only if
    $\nabla E(x) = 0$.
  \item \emph{Invariant inertia.} At a critical point $x^*$ the second
    differential $d^2E(x^*)[u,u'] = u^{\top} H_Z(x^*)\, u'$ is a symmetric
    bilinear form defined without a metric or a
    connection~\cite{absilOptimizationAlgorithmsMatrix2008,boumalIntroductionOptimizationSmooth2023}.
    Its $G$-self-adjoint representative is $G(x^*)^{-1} H_Z(x^*)$, which is
    similar to $G(x^*)^{-1/2} H_Z(x^*)\, G(x^*)^{-1/2}$, and that matrix is
    congruent to $H_Z(x^*)$. By Sylvester's Law of
    Inertia~\cite{hornMatrixAnalysis2012} the numbers of negative, zero and
    positive eigenvalues, and so the Morse index of a non-degenerate
    critical point, are the same for every such $G$.
\end{enumerate}
The linear algebra is
classical~\cite{absilOptimizationAlgorithmsMatrix2008,boumalIntroductionOptimizationSmooth2023}.
Its use here is as a design rule. The metric can be chosen for cost and for
the basin a search falls into, and the stationary points stay those of \(E\).
The eigenvalues \(\mu\) themselves are not preserved, so frequencies and
prefactors are taken from the mass-weighted Hessian. Basins of attraction are unchanged by a conformal
rescaling \(G \mapsto f(x)\,G\) with \(f > 0\), which is why the ridge form of
equation~\eqref{eq:metric} and \(\hat{G}_{\mathrm{OAS}}\) share their descent
curves, and otherwise depend on \(G\) (Fig.~\ref{fig:theory}). We prove no
general statement on the direction or size of that change. Positive definiteness is the only
requirement of the proposition, and the ridge supplies it:
\(\lambda_{\mathrm{eff}}(x) > 0\) wherever \(\|J_Z(x)\|_F > 0\), and
\(\hat{G}_{\mathrm{OAS}} = I_{k_{\mathrm{free}}}\) where \(A = 0\). The
integer sample count \(n_{\mathrm{s}}\) and the clip at
\(\rho_{\mathrm{OAS}} = 1\) make \(\hat{G}_{\mathrm{OAS}}(x)\) piecewise smooth
in \(x\), which the proposition tolerates. The clip is reached in practice. A three- or
four-atom molecule has as many interatomic distances as internal coordinates,
\(n_{\mathrm{s}} = k_{\mathrm{free}}\). Every chart of HCN reaches
\(\rho_{\mathrm{OAS}} = 1\) and the Euclidean metric on all images, and the
formaldehyde band crosses the clip along the path. On a clipped image the band
takes the \(\rho_{\mathrm{OAS}} \to 1\) limit of the ridge form, in which the
descriptor spring and the descriptor weight of the tangent vanish. The larger
molecules do not clip: \(\rho_{\mathrm{OAS}}\) lies between 0.20 and 0.74 and falls as the molecule grows (Fig.~\ref{fig:pullback}c). No saddle is therefore created or
lost at symmetry folds or at the descriptor degeneracies of Pozdnyakov et
al.~\cite{pozdnyakovIncompletenessAtomicStructure2020}, where distinct structures share one descriptor, or wherever
\(\ker(J_Z)\) is nontrivial.
\subsection*{Multi-saddle launches, deflation and the whitened dimer}

Every search of the multi-saddle test starts from the \(D_{5\mathrm{h}}\)
minimum \(x_0\) of \(\mathrm{LJ}_7\), in reduced Lennard-Jones units. The
metric is \(P = I_{3N} + Z(\hat{G}_{\mathrm{OAS}}(x_0) - I_{k_{\mathrm{free}}})Z^{\top}\)
for the per-atom SOAP chart, assembled once at \(x_0\) and held fixed. On the
reduced space \(\hat{G}_{\mathrm{OAS}}\) is \(G_{\lambda}\) at
\(\lambda = \lambda_{\mathrm{OAS}}\) up to a positive factor, which the
normalizations below remove, and we therefore write \(G_{\lambda}\) for it in
Results.

A launch policy is the rule that turns a random draw into the starting
direction of one search. Each policy draws a Gaussian vector
\(z \in \mathbb{R}^{3N}\) and removes its rigid-body components. A Cartesian
launch uses \(z\). A \(G_{\lambda}^{-1}\)-shaped launch uses \(P^{-1}z\), which
lengthens the draw along directions in which the descriptor changes slowly.
The direction \(d\) is normalized to unit Euclidean length, the search starts
at \(x_0 + 0.38\,d\) with \(d\) as its initial mode, and it follows the minimum
mode with a Lanczos estimate of the lowest
curvature~\cite{olsenComparisonMethodsFinding2004} for at most
\MsSeedEuclIters{} iterations (force tolerance \(10^{-3}\), step cap \(0.12\)).

Deflation removes from a new launch direction the escape directions of the
mechanisms already found. Each cataloged mechanism \(m\) stores one escape
direction \(e_m\), and a deflated launch uses
\(d - \sum_m \langle e_m, d\rangle e_m\), with
\(\langle a, b\rangle = a^{\top}Pb\) for the metric policies
(\(G_{\lambda}\)-orthogonalized deflation) and \(a^{\top}b\) for the Cartesian
ones. If less than \(10^{-6}\) of the norm remains, the undeflated direction is
launched. The escape direction comes from the change of the per-atom SOAP
vector between the minimum and the new saddle,
\(\Delta p = p(x_{\mathrm{TS}}) - p(x_0)\), pulled back with
\(J_0 = J(x_0)\). The metric policies store \(P^{-1}J_0^{\top}\Delta p\). The
Cartesian SOAP deflation stores the covector \(J_0^{\top}\Delta p\) itself,
which we call unraised because its index is not raised with the inverse
metric. The Kabsch control stores the Kabsch-aligned displacement
\(x_{\mathrm{TS}} - x_0\). Every stored direction has its rigid-body
components removed and is orthonormalized against the catalog in the inner
product of its policy.

The energy check decides what enters the catalog. A converged search is
tested only if its energy above the minimum lies between \(0.05\) and
\(4.0\,\varepsilon\). It counts as an index-1 hit if the Hessian at the final
point has one negative eigenvalue, and as a new mechanism unless a cataloged
saddle lies within \(0.015\,\varepsilon\) in barrier and within \(0.15\) in
the distance between pooled SOAP vectors. The seven policies are Cartesian
random launches, Cartesian launches with SOAP deflation, Cartesian launches
with Kabsch deflation, \(G_{\lambda}^{-1}\)-shaped launches, these with
\(G_{\lambda}\)-orthogonalized deflation, and the whitened dimer without and
with deflation.

The whitened dimer runs the same minimum-mode search in the coordinates
\(y = L^{\top}(x - x_0)\), where \(P(x_0) = LL^{\top}\), with gradient
\(L^{-1}\nabla E\) and Hessian \(L^{-1}HL^{-\top}\). With \(g_{\min}\) and
\(g_{\max}\) the smallest and largest eigenvalue of \(P\) on the reduced
space, the force tolerance is \(10^{-3}/\sqrt{g_{\max}}\) and the step cap
\(0.12\sqrt{g_{\min}}\), so that no Cartesian step exceeds the Cartesian cap.
Its budget is the same \MsSeedMdimIters{} iterations.

OCI-NEB on a Riemannian band~\cite{goswamiOptimalClimbingImage2026} climbs in
the same way. At the climbing image \(x_0\) the columns of \(B\) are a
\(G_{\lambda}\)-orthonormal basis of the constraint-free subspace, scaled by
the root of the mean eigenvalue of the metric so that a unit length is an
\AA{}ngstr$\backslash$"om on average. The climb runs in the coordinates \(y\) of
\(x = x_0 + By\), with gradient \(B^{\top}\nabla E\) and Hessian
\(B^{\top} H B\), which has the inertia of the constraint-free Hessian. The
alignment \(|\hat{d}\cdot\hat{\tau}|\) of the mode with the band tangent is
taken in these coordinates. The trigger factor \(0.31\) on the force of the
initial path and the alignment tolerance \(0.85\) are the published values, and
convergence is tested on the Cartesian force of the climbing image.
\subsection*{Computational details and software}

The pure-Rust structural descriptors (\texttt{rgdesc}), manifold optimizers (\texttt{rgmin}~\cite{goswamiRgmin2026}),
saddle drivers (\texttt{rgsaddle}~\cite{goswamiRgsaddle2026}), and
compensated arithmetic (\texttt{rgsafemath}) share one Cap'n Proto configuration schema (\texttt{rgconf}) and compile
without C++ or \texttt{libtorch} runtime dependencies. The reproduction
archive pins the revision of each library used for the benchmarks.

For all chain-of-states
benchmarks, we use \(N_{\mathrm{im}} = 7\) images (five moving interior
images), IDPP path guesses unless noted otherwise, energy-weighted springs and
global two-loop L-BFGS (history size 10) with curvature reset whenever
the climbing image activates or changes index. The foundation-MLIP bands, the endpoint-rotation sweep, local relaxation, the
Hessian index checks and the \(\mathrm{LJ}_7\) multi-saddle search use OAS
shrinkage (\texttt{damping = 0.0}, equation~\eqref{eq:oas_shrinkage}). A fixed
dimensionless ridge is used where the ridge itself is the subject or the test
isolates another component: \(\lambda = 10^{-3}\) for the scale-collapse and model/GFN2-xTB
sweeps, \(\lambda = 10^{-2}\) for the tangent ablation, and \(\lambda = 0.1\)
for Fig.~\ref{fig:theory}.

The descriptor settings are the remaining parameters
of the metric and were fixed in advance: per-atom SOAP with cutoff
\(5.0\,\text{\AA}\), \(n_{\max} = 4\), \(l_{\max} = 3\) and Gaussian width
\(0.35\,\text{\AA}\); per-atom ACE with cutoff \(5.0\,\text{\AA}\),
\(n_{\max} = 3\) and \(l_{\max} = 3\) (cutoffs of \(3.5\) in reduced units
on \(\mathrm{LJ}_7\) and \(4.5\,\text{\AA}\) on \(\mathrm{Cu}(100)\)); and the
Morse-pair chart
\(p_{ab} = e^{-\alpha_{\mathrm{M}} (r_{ab} - r_e)/r_e} + \beta_{\mathrm{M}} r_e / r_{ab}\)
over all atom pairs \(a < b\) at distance \(r_{ab}\), with
\(\alpha_{\mathrm{M}} = 1.7\), \(\beta_{\mathrm{M}} = 0.01\) and
\(r_e = 1.5\,\text{\AA}\).

The analytical HCN model is defined in the
benchmark driver and is not a literature parametrization. With \(m\) the
C--N midpoint and \(t\) the projection of \(r_{\mathrm{H}} - m\) on the
C--N axis, it is
\(V = 20(\|r_{\mathrm{N}} - r_{\mathrm{C}}\| - 1.16)^2 + 8(\|r_{\mathrm{H}} - m\| - 1.65)^2 + 1.5\,e^{-2t^2}\),
with a T-shaped saddle at \(t = 0\).
Paths converge to
a maximum projected force of \(0.03\,\mathrm{eV/\text{\AA}}\) on the three- and
four-atom molecules and \(0.05\,\mathrm{eV/\text{\AA}}\) on the larger ones, within a 250-step
budget (200 steps for the tangent ablation). Reported force-call counts exclude
saddle-index Hessian actions, descriptor evaluations and the
Jacobi-preconditioned conjugate-gradient (PCG) solves with \(P\). Every paired
comparison calls the identical potential backend dynamically through the C
interface of the potential library \texttt{rgpot}: GFN2-xTB
(\texttt{xtb}~6.7.1)~\cite{bannwarthGFN2xTB2019},
UMA-S-1.1 (the \texttt{omol} task exported ahead of time as a compiled
PyTorch AOTInductor package)~\cite{woodUmaFamilyUniversal2025,levineOpenMolecules2025},
and Metatomic (\texttt{PET-MAD~s~v1.5.0})~\cite{bigiMetatensorMetatomicFoundational2025,mazitovPetmadLightweightUniversal2025}.

Python bindings compile a Cap'n-Proto-free \texttt{nanobind}
extension (\texttt{rgsaddle.DescriptorBand} and
\texttt{rgsaddle.ase.DescriptorNEB}) with lazy adapters for the Atomic
Simulation Environment (ASE)~\cite{larsenAtomicSimulationEnvironment2017},
\texttt{readcon}~\cite{goswamiReadconcoreConConvel2026}, and
\texttt{chemfiles}~\cite{frauxChemfiles2020}. All \(\GprDescTotalTraj{}\)
reaction trajectories are stored in one memory-mapped
\texttt{readcon-db}~\cite{goswamiReadconDb2026} LMDB corpus with
\(\num{\ReadconWorstErr}\,\text{\AA}\) round-trip error. Every figure and
manuscript artifact is rendered deterministically through
Snakemake~\cite{molderSustainableDataAnalysis2021}, reproducible environment
tooling~\cite{goswamiWailordParsersReproducibility2022,goswamiReproducibleHighPerformance2022,goswamiContinuousIntegrationTeX2021},
\texttt{rgpycrumbs}~\cite{goswamiRgpycrumbs2026}, and
\texttt{chemparseplot}~\cite{goswamiChemparseplot2026}.
\subsection*{Statistical analysis}
\label{sec:stats}
Effects are estimated with the Bayesian hierarchical models of
Ref.~\cite{goswamiBayesianHierarchicalModels2025}: negative binomial models
for force calls and Bernoulli models for success, each with a random intercept
per task, reported as posterior medians with 95\% credible intervals (CrI).
Model definitions, priors, diagnostics and model comparison are in
Supplementary Section~8.
\section*{Data Availability}

{\raggedright
All benchmark records are public. The reproducibility repository
\url{https://github.com/HaoZeke/rgdesc_neb_repro} holds the Snakemake and Pixi
workflow that regenerates every table, macro and figure from the pinned
upstream revisions, together with the \ArchiveCsvCount{} benchmark CSV tables,
the \GprDescTotalTraj{} canonical \texttt{.con} path archives, figure provenance
sidecars and \texttt{SHA256SUMS}. The same records are mirrored as the Hugging
Face dataset \url{https://huggingface.co/datasets/rgoswami/rgdesc-neb-repro}, and
the release (\texttt{rgdesc-neb-repro-v1.4.1.tar.gz}) is archived on Zenodo at
\url{https://doi.org/10.5281/zenodo.25469186}~\cite{goswamiRgdescNebRepro2026}; the workflow rebuilds the
\texttt{readcon-db} LMDB corpus from the archived \texttt{.con} paths. Data records are licensed under
CC-BY-4.0 and the workflow scripts under MIT.\par}
\section*{Code Availability}

{\raggedright
All companion software libraries are publicly available under the MIT license:
\url{https://github.com/OmniPotentRPC/rgdesc} (v0.3.0; documentation at \url{https://rgdesc.rgoswami.me}),
\url{https://github.com/OmniPotentRPC/rgmin} (v1.6.0; PyPI,
DOI:~10.5281/zenodo.24437655)~\cite{goswamiRgmin2026},
\url{https://github.com/OmniPotentRPC/rgsaddle} (v2.0.0; PyPI,
DOI:~10.5281/zenodo.23652319)~\cite{goswamiRgsaddle2026},
\url{https://github.com/OmniPotentRPC/rgconf} (crates.io and PyPI),
\url{https://github.com/OmniPotentRPC/rgsafemath} (\texttt{rgsafemath-core} on crates.io and
\texttt{rgsafemath} on PyPI),
\url{https://github.com/HaoZeke/chemparseplot} (PyPI,
DOI:~10.5281/zenodo.18529752)~\cite{goswamiChemparseplot2026}, and
\url{https://github.com/HaoZeke/rgpycrumbs} (PyPI,
DOI:~10.5281/zenodo.18529798)~\cite{goswamiRgpycrumbs2026}. The end-to-end
Snakemake and Pixi workflow reproducing every table, macro and figure is
public at \url{https://github.com/HaoZeke/rgdesc_neb_repro}, pins the revision
of every library, and is archived at
\url{https://doi.org/10.5281/zenodo.25469186}~\cite{goswamiRgdescNebRepro2026}.\par}
\section*{Acknowledgements}

Computations were carried out on the Elja cluster at the University of Iceland
and on local Slurm compute nodes managed by TurtleTech ehf. The author thanks
Hannes J\'{o}nsson and Miha Gunde for helpful discussions on
transition-structure certification, adaptive pruning and structural alignment,
and Michele Ceriotti for discussions on NEB calculations in SOAP space, which
were a precursor to this work. He
acknowledges support from his family and in-laws, particularly Ruhila Goswami,
Prof. D. Goswami, S. Goswami, Dr. A. Goswami, and Dr. M. Sallermann.
Ruhila Goswami designed the color palette used for every figure. He thanks his
pets Ar\'{i}, Yoda, Jude, Crystee, Thor, Loki, and the garden cats
for their company, with a special note to Salem,
TuiTui and Snoopy in memoriam, and Ami the cactus and his
plants for their constant companionship throughout this work. Dedicated, with
love, to the memory of Cosmo, a baby bird.
\section*{Funding}

This research did not receive any specific grant from funding agencies in the
public, commercial, or not-for-profit sectors.
\section*{Author Contributions}

Rohit Goswami conceived the scale-normalized Riemannian descriptor pullback
metric, formulated Proposition~1, implemented the pure-Rust libraries, ran all benchmarks,
generated all figures and reproducibility archives, and wrote the manuscript.
\section*{Competing Interests}

The author declares no competing financial or non-financial interests.

\bibliographystyle{naturemag}
\bibliography{refs}

\clearpage
\section*{Extended Data}
\setcounter{figure}{0}
\setcounter{table}{0}
\renewcommand{\figurename}{Extended Data Fig.}
\renewcommand{\tablename}{Extended Data Table}

\begin{figure}[htbp]
  \centering
  \includegraphics[width=\textwidth]{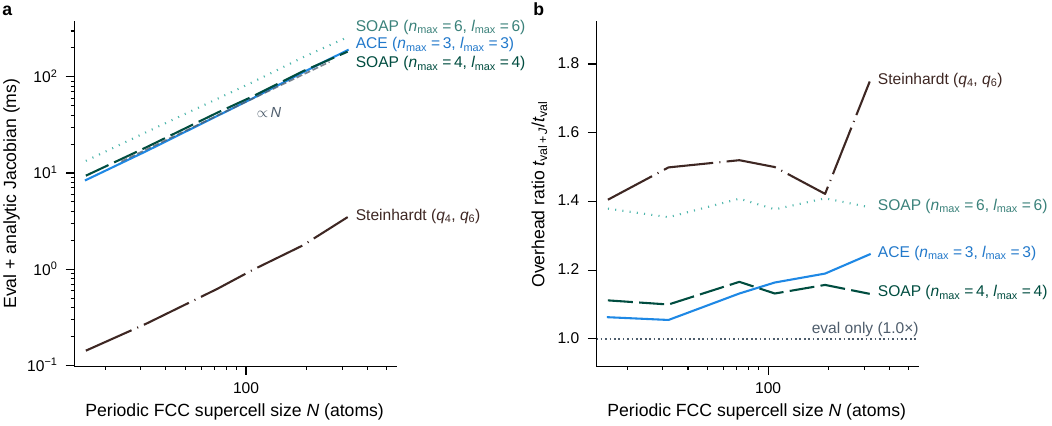}
  \caption{\textbf{Linear-scaling evaluation of structural descriptors and analytic Jacobians.}
  \textbf{a}, Single-thread evaluation plus analytic Jacobian wall time on periodic FCC supercells ($N = 16\text{--}320$ atoms).
  \textbf{b}, Overhead ratio $t_{\mathrm{val}+J} / t_{\mathrm{val}}$ across SOAP, ACE and Steinhardt charts; at $N = 320$, SOAP takes \SoapThreeTwentyOverhead{}$\times$ evaluation time while Steinhardt overhead increases with supercell size. The quoted SOAP timings use $n_{\max}=4$, $l_{\max}=4$ with a $4.5\,\text{\AA}$ cutoff, a larger angular basis than the band calculations ($n_{\max}=4$, $l_{\max}=3$), and a second SOAP basis with $n_{\max}=l_{\max}=6$ is also timed. The timings cover the descriptor and its Jacobian and exclude the assembly and factorization of the metric, which cost $O(D\,k_{\mathrm{free}}^2 + k_{\mathrm{free}}^3)$ per configuration (Methods).}
  \label{edfig:scaling}
\end{figure}

\begin{figure}[htbp]
  \centering
  \includegraphics[width=\textwidth]{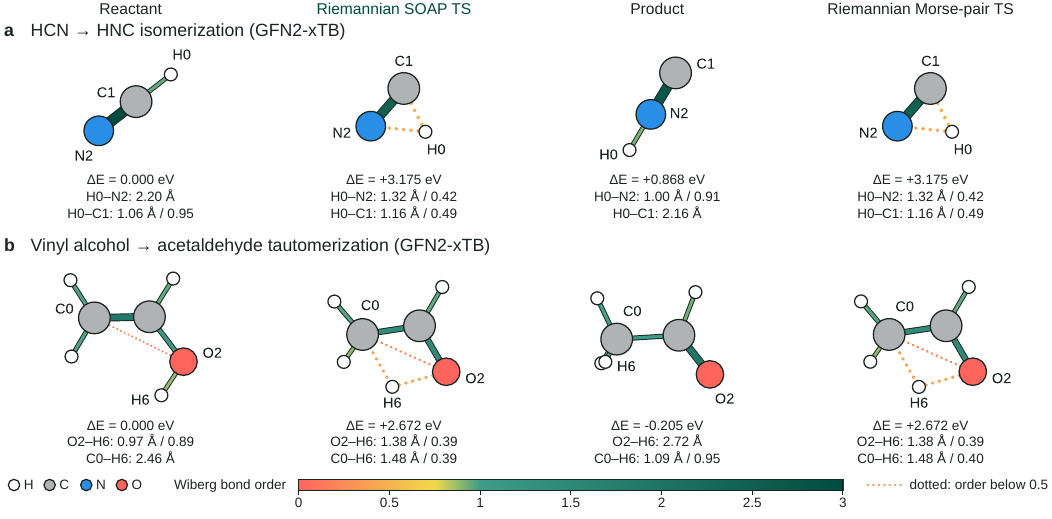}
  \caption{\textbf{GFN2-xTB bond orders across reactant, Riemannian SOAP and Morse-pair TS and product.}
  Mass-weighted Kabsch alignment~\cite{kabschSolutionBestRotation1976} holds the heavy-atom frame fixed while edge shading encodes Wiberg bond orders along the converged bands for \textbf{a}, $\mathrm{HCN \leftrightarrow HNC}$ and \textbf{b}, vinyl alcohol $\leftrightarrow$ acetaldehyde.}
  \label{edfig:xtb_wbo}
\end{figure}

\begin{figure}[htbp]
  \centering
  \includegraphics[width=\textwidth]{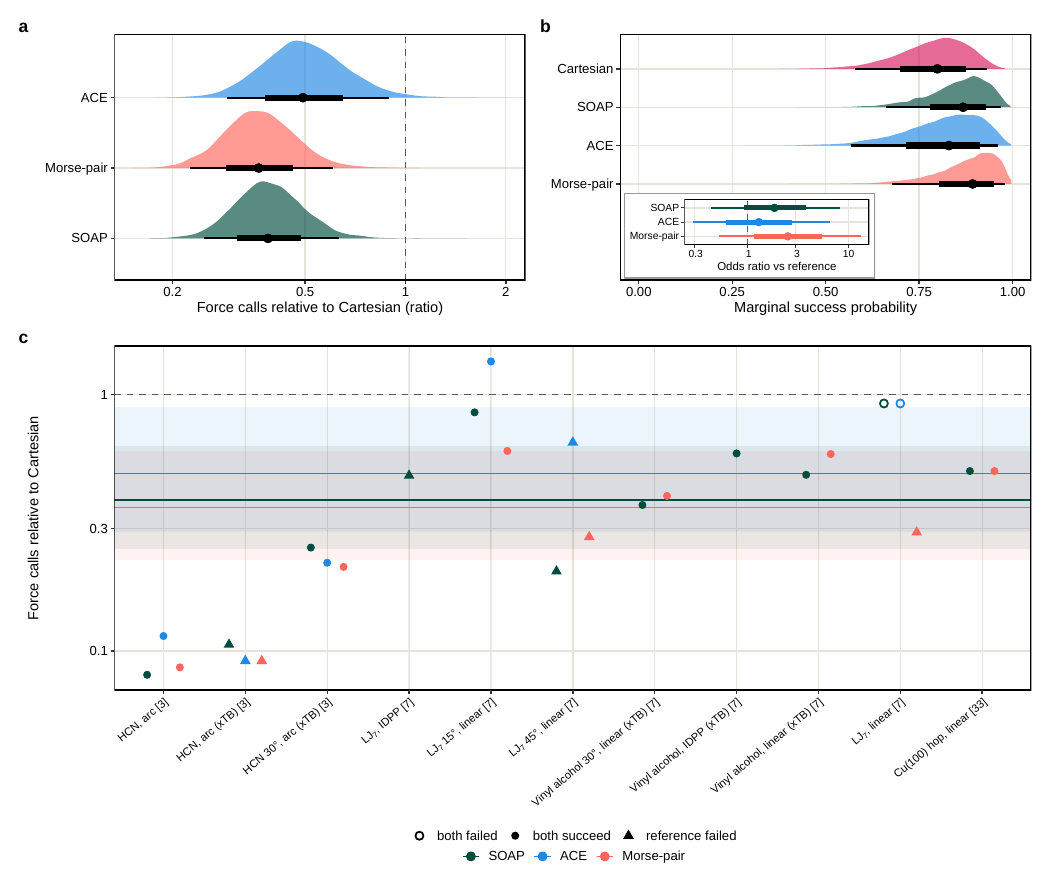}
  \caption{\textbf{Chart effects on GFN2-xTB and model-surface bands from a Bayesian hierarchical model.}
  Tasks are HCN isomerization, Wales \(\mathrm{LJ}_7\) (\(D_{5\mathrm{h}} \to C_{3\mathrm{v}}\), aligned and rotated endpoints), periodic \(\mathrm{Cu}(100)\) adatom diffusion, and GFN2-xTB \(\mathrm{HCN \leftrightarrow HNC}\) and vinyl alcohol \(\leftrightarrow\) acetaldehyde with aligned and rotated endpoints.
  \textbf{a}, Posterior multiplicative change in force calls relative to the Cartesian band averaged over tasks (chart \(+\) source model, L-BFGS bands, successful runs). Points are medians, thick and thin bars the 66\% and 95\% credible intervals; the dashed line marks no change.
  \textbf{b}, Population-averaged posterior success probability marginalized over task random effects, with odds ratios relative to the Cartesian band (inset).
  \textbf{c}, Per-task force-call ratios ordered by atom count, with the model estimates from \textbf{a} as bands.}
  \label{edfig:stats_small}
\end{figure}

\begin{figure}[htbp]
  \centering
  \includegraphics[width=\textwidth]{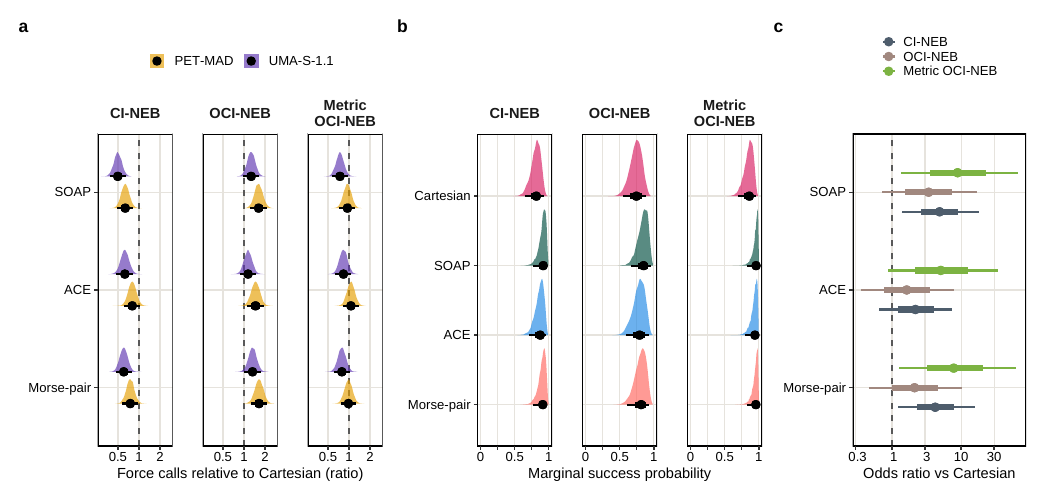}
  \caption{\textbf{Chart effects on foundation-potential bands from a Bayesian hierarchical model.}
  \textbf{a}, Posterior multiplicative change in force calls relative to the Cartesian band averaged over tasks, from the chart \(\times\) (scheme \(+\) potential) negative binomial model fitted to successful runs. Points are medians, thick and thin bars the 66\% and 95\% credible intervals; the dashed line marks no change.
  \textbf{b}, Population-averaged posterior success probability marginalized over task random effects, averaged over UMA-S-1.1 and PET-MAD. \textbf{c}, Odds ratios of success relative to the Cartesian band for each scheme.}
  \label{edfig:stats_bands}
\end{figure}

\begin{figure}[htbp]
  \centering
  \includegraphics[width=\textwidth]{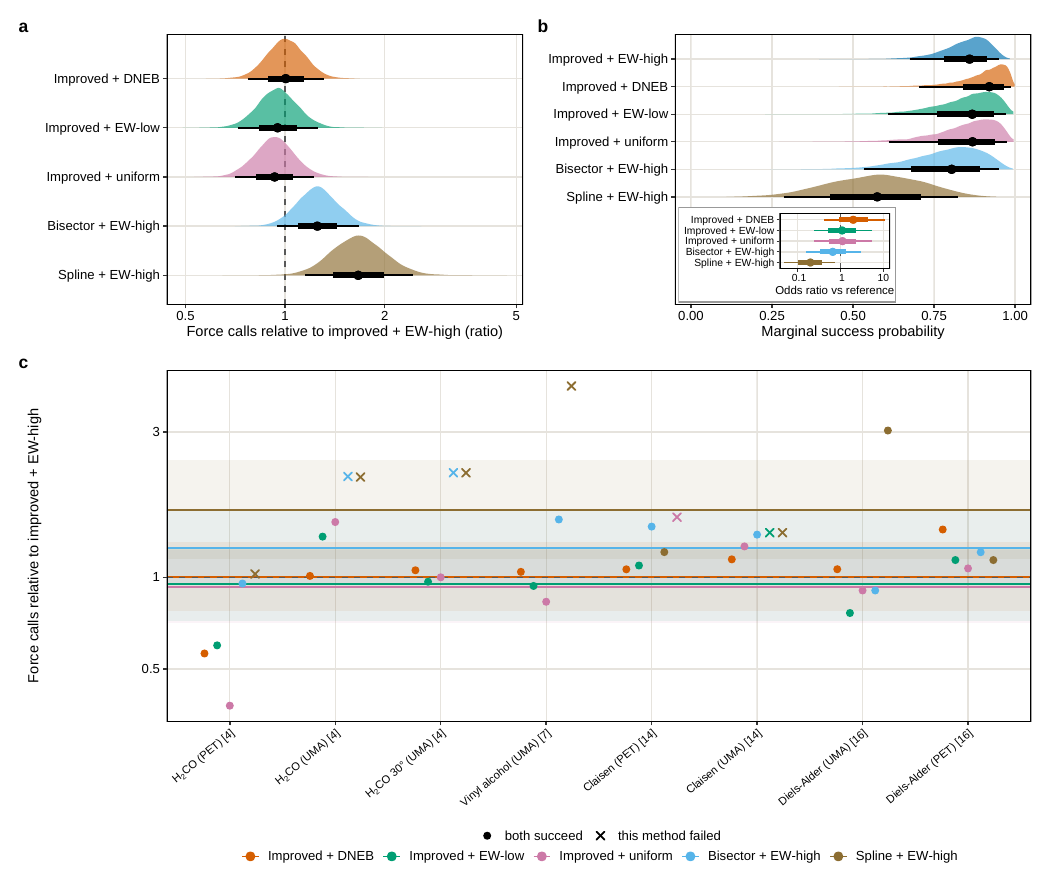}
  \caption{\textbf{Tangent, spring and DNEB variants of the Riemannian SOAP band on \TangentDataImprovedRuns{} MLIP reactions from a Bayesian hierarchical model.}
  \textbf{a}, Posterior multiplicative change in force calls relative to the improved Henkelman--J\'onsson tangent with higher-endpoint energy-weighted springs, averaged over reactions. Points are medians, thick and thin bars the 66\% and 95\% credible intervals; the dashed line marks no change.
  \textbf{b}, Population-averaged posterior success probability marginalized over reaction random effects, with odds ratios relative to the improved tangent (inset).
  \textbf{c}, Per-reaction force-call ratios ordered by atom count; crosses mark failed runs, and bands are the model estimates from \textbf{a}.}
  \label{edfig:tangent_ablation}
\end{figure}

\FloatBarrier

\begin{table}[htbp]
  \centering
  \caption{\textbf{GFN2-xTB force evaluations and certified index-1 barriers for aligned ($0^\circ$) and rotated ($30^\circ$) endpoints.} Asterisk (*) marks failure to converge within 250 steps; \XtbTotalConvCount{}/\XtbTotalRunCount{} runs converged overall (all \XtbTotalConvCount{}/\XtbTotalConvCount{} converged paths certified $\text{index}=1$, including \XtbRiemCertified{}/\XtbRiemAll{} Riemannian runs). Dashes (---) mark methods not part of that sub-sweep: Kabsch applies only to rotated endpoints, ACE was evaluated on HCN, and the IDPP comparison paired Cartesian and SOAP on vinyl alcohol.}
  \label{edtab:xtb}
  \begin{tabular}{@{}lccccc@{}}
    \toprule
    Reaction (init., barrier) & Cartesian & Kabsch & SOAP & ACE & MorsePair \\
    \midrule
    $\mathrm{HCN \leftrightarrow HNC}$ ($0^\circ$, arc, \XtbHcnBarrier{}\,eV) & \XtbHcnCartCalls{}* & --- & \XtbHcnSoapCalls{} & \textbf{\XtbHcnAceCalls{}} & \textbf{\XtbHcnMorseCalls{}} \\
    $\mathrm{HCN \leftrightarrow HNC}$ ($30^\circ$, arc, \XtbHcnBarrier{}\,eV) & \XtbHcnRotCartCalls{} & \XtbHcnRotKabschCalls{}* & \XtbHcnRotSoapCalls{} & \XtbHcnRotAceCalls{} & \textbf{\XtbHcnRotMorseCalls{}} \\
    $\mathrm{CH_2{=}CHOH \leftrightarrow CH_3CHO}$ ($0^\circ$, linear, \XtbVinylBarrier{}\,eV) & \XtbVinylCartCalls{} & --- & \textbf{\XtbVinylSoapCalls{}} & --- & \XtbVinylMorseCalls{} \\
    $\mathrm{CH_2{=}CHOH \leftrightarrow CH_3CHO}$ ($0^\circ$, IDPP, \XtbVinylBarrier{}\,eV) & \XtbVinylIdppCartCalls{} & --- & \textbf{\XtbVinylIdppSoapCalls{}} & --- & --- \\
    $\mathrm{CH_2{=}CHOH \leftrightarrow CH_3CHO}$ ($30^\circ$, linear, \XtbVinylBarrier{}\,eV) & \XtbVinylRotCartCalls{} & \XtbVinylRotKabschCalls{}* & \textbf{\XtbVinylRotSoapCalls{}} & --- & \XtbVinylRotMorseCalls{} \\
    \bottomrule
  \end{tabular}
\end{table}

\begin{table}[htbp]
  \centering
  \small
  \caption{\textbf{Foundation MLIP force evaluations across six Baker reactions on UMA-S-1.1 and Metatomic PET-MAD.} Asterisk (*) marks failure to converge within 250 steps; dagger ($\dagger$) marks the dissociated allyl--vinoxy radical pair on UMA Claisen, which does not connect the endpoints (\UmaClaisenCartBarrier{}\,eV, $\mu_0 = \ClaisenIrcCartLam{}\,\text{eV/\AA}^2$, $\mathrm{C2\text{--}O5}=\ClaisenIrcCartCtwoOfive{}\,\text{\AA}$, $\mathrm{C0\text{--}C4}=\ClaisenIrcCartCzeroCfour{}\,\text{\AA}$). \MlipRiemConv{} of the \MlipRiemTotal{} OAS Riemannian bands are certified $\text{index}=1$; the two UMA-S-1.1 ACE formaldehyde bands reached the 250-step budget.}
  \label{edtab:mlip}
  \begin{tabular}{@{}lcccc@{\hspace{1.2em}}cccc@{}}
    \toprule
    & \multicolumn{4}{c}{UMA-S-1.1 (\texttt{omol})} & \multicolumn{4}{c}{Metatomic (\texttt{PET-MAD s v1.5.0})} \\
    \cmidrule(lr){2-5}\cmidrule(lr){6-9}
    Reaction & Cart. & SOAP & ACE & Morse & Cart. & SOAP & ACE & Morse \\
    \midrule
    \MlipEdTableRows
    \bottomrule
  \end{tabular}
\end{table}

\begin{table}[htbp]
  \centering
  \small
  \caption{\textbf{Where the metric enters each operation.} \(P = I_{3N} + Z(\hat{G}_{\mathrm{OAS}} - I_{k_{\mathrm{free}}})Z^{\top}\) is the metric on all \(3N\) coordinates, and \(z\) is a Gaussian random vector.}
  \label{edtab:metric_entry}
  \begin{tabular}{@{}p{0.24\textwidth}p{0.44\textwidth}p{0.26\textwidth}@{}}
    \hline
    Operation & Metric-dependent quantity & Left Euclidean \\
    \hline
    CI-NEB band & Tangent \(Z G_{\lambda}^{-1} J_Z^{\top}\hat{\tau}_p\), fold-guard weight \(\phi_{\mathrm{Tik}}\), spring prefactor of equation~\eqref{eq:natgrad_spring} & Force projections, climbing image, L-BFGS step \\
    Manifold L-BFGS & Gradient \(Z\hat{G}_{\mathrm{OAS}}^{-1}Z^{\top}\nabla E\) by Cholesky solve, inner product, vector transport & Additive retraction \\
    Preconditioned L-BFGS & Initial inverse Hessian \(\gamma_k P^{-1}\) by sparse conjugate-gradient solves & Step cap, curvature pairs \\
    Saddle launches on \(\mathrm{LJ}_7\) & Launch direction \(P^{-1}z\), deflation in the inner product \(a^{\top}Pb\) & Minimum-mode search \\
    Whitened dimer & Coordinates \(y = L^{\top}(x - x_0)\) with \(P(x_0) = LL^{\top}\), step limits & None \\
    \hline
  \end{tabular}
\end{table}
\end{document}


\rgsupplementbanner[Supplementary Information]
\noindent{\large\sffamily\bfseries\color{rgsteel} A Scale-Normalized Riemannian Descriptor Metric for Potential Energy Surface Exploration}\\[0.25em]
{\small\sffamily\color{rgmute} Rohit Goswami (ORCID:~0000-0002-2393-8056) $\cdot$ TurtleTech ehf., Science Institute (Univ.\ of Iceland) \& SURF B.V.}\vspace{1.0em}
\section{Finite-difference check of analytic Jacobians and compensated normal equations}

Every differentiable structural descriptor in \texttt{rgdesc-core}, the core
crate of \texttt{rgdesc} v0.3.0 (SOAP, ACE, Steinhardt \(Q_l\), Morse-pair and
inverse-distance) is checked against central finite differences
(\(h = 10^{-6}\,\text{\AA}\)) across free molecular geometries and periodic
face-centered cubic (FCC) supercells. Across all tested descriptor families and
boundary conditions, the worst elementwise finite-difference discrepancy is
\num{\WorstFdJacErr}, and descriptors change by at most
\num{\WorstInvErr} under rigid \(E(3)\) motions and atomic
permutations (of the order of the IEEE-754 double-precision epsilon).

Within \texttt{rgdesc-core} and \texttt{rgsaddle}, the unweighted reduced
pullback Gram matrix \(A = J_Z^{\top} J_Z\), Frobenius scale \(\|J_Z\|_F^2\),
modified Gram--Schmidt orthonormalization projections, and Riemannian tangent
and spring inner products are accumulated in 106-bit compensated arithmetic
using \texttt{rgsafemath-core::dot2} and \texttt{Sum2}. A unit test of
\texttt{rgdesc-core}
(\texttt{pullback\_compensated\_gram\_preserves\_precision\_on\_canceling\_jacobian}
in \texttt{crates/rgdesc-core/src/analysis.rs}) builds a right-hand side
\(J^{\top}\Delta p\) in which terms of magnitude \(\PullbackCancelMagnitude{}\)
cancel to order one, and asserts that the compensated Gram solve returns both
components of the known pullback step to within \(\PullbackCancelTol{}\). All
\GprDescTotalTraj{} reaction trajectories round-trip through canonical
\texttt{readcon} \texttt{.con} archives with worst coordinate discrepancy
\(\num{\ReadconWorstErr}\,\text{\AA}\).

On periodic face-centered cubic (FCC) supercells up to \(N = 320\) atoms,
cell-linked neighbor lists keep single-thread SOAP, ACE and Steinhardt
evaluation \(O(N)\). Reusing density coefficients keeps the SOAP and ACE
Jacobian overhead close to the evaluation cost. At \(N = 320\), SOAP takes
\(\SoapThreeTwentyEvalMs{}\,\mathrm{ms}\) to evaluate and
\(\SoapThreeTwentyJacMs{}\,\mathrm{ms}\) with the Jacobian, a ratio of
\(\SoapThreeTwentyOverhead{}\times\). The overhead of the global Steinhardt
descriptor grows with system size (Extended Data Fig.~1).
\section{Complete foundation MLIP benchmark table}

Main-text Fig.~6 maps the converged Diels--Alder
band. Supplementary Table~\ref{tab:si_mlip_full} compiles all \MlipTotalRuns{} CI-NEB calculations
across six Baker reactions on UMA-S-1.1 (the \texttt{omol} task as a
compiled PyTorch AOTInductor package, \texttt{.pt2}) and Metatomic
(\texttt{PET-MAD~s~v1.5.0} \texttt{.pt}), invoked dynamically through the C
interface of the potential library \texttt{rgpot}. Each path starts from an IDPP
interpolation with five moving interior images (seven total) and runs with
energy-weighted springs, L-BFGS (history size 10) with curvature reset upon climbing
activation or index change, closed-form OAS shrinkage (\texttt{damping = 0.0})
for Riemannian charts, a projected-force threshold of
\(0.03\,\mathrm{eV/\text{\AA}}\), and a 250-step limit. Every converged
transition structure is certified by block-Lanczos Hessian diagonalization with
Eckart rigid-mode projection (\texttt{rgsaddle::saddle\_index}).

{\footnotesize
\begin{longtable}{@{}llllrrrrr@{}}
\caption{Complete \MlipTotalRuns{}-run Baker reaction benchmark on UMA-S-1.1 (\texttt{omol}) and Metatomic (\texttt{PET-MAD~s~v1.5.0}) under closed-form OAS shrinkage. Dagger ($\dagger$) marks the unconverged dissociated allyl--vinoxy radical pair on UMA Claisen ($\mathrm{C2\text{--}O5}=\ClaisenIrcCartCtwoOfive{}\,\text{\AA}$, $\mathrm{C0\text{--}C4}=\ClaisenIrcCartCzeroCfour{}\,\text{\AA}$); all three Riemannian OAS charts (SOAP, ACE, Morse-pair) locate the IRC-verified concerted [3,3]-sigmatropic TS ($\mathrm{C2\text{--}O5}=\ClaisenIrcOasCtwoOfive{}\,\text{\AA}$, $\mathrm{C0\text{--}C4}=\text{\ClaisenIrcOasCzeroCfour{}}\,\text{\AA}$). Units of $\mu_0$ are $\mathrm{eV/\text{\AA}^2}$.}\label{tab:si_mlip_full}\\
\toprule
Engine & Reaction & Method & Desc. & Conv. & Calls & $\Delta E^\ddagger$ (eV) & $\mu_0$ & Idx \\
\midrule
\endfirsthead
\toprule
Engine & Reaction & Method & Desc. & Conv. & Calls & $\Delta E^\ddagger$ (eV) & $\mu_0$ & Idx \\
\midrule
\endhead
\bottomrule
\endfoot
\MlipSiFullRows
\end{longtable}
}
\section{Analytical, cluster, periodic-slab and GFN2-xTB summary}

\begin{figure}[htbp]
  \centering
  \includegraphics[width=\textwidth]{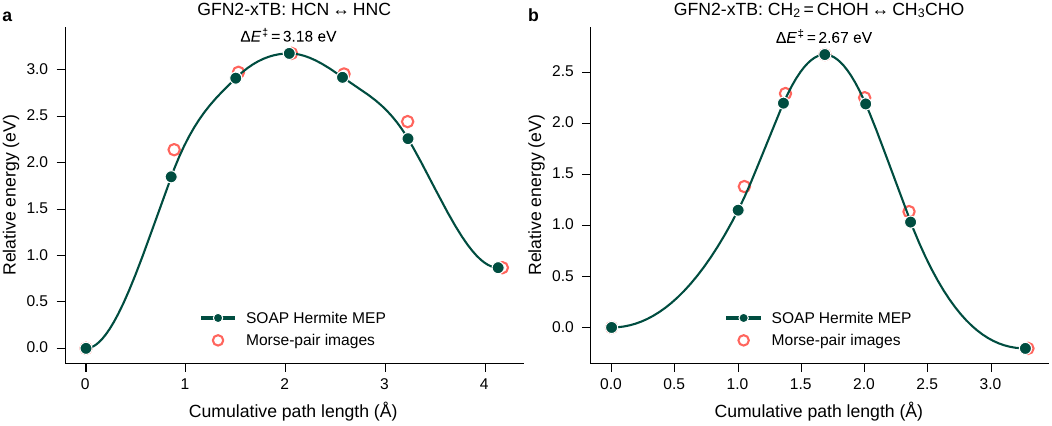}
  \caption{\textbf{GFN2-xTB minimum-energy profiles.}
  Energy profiles along the converged Riemannian SOAP bands for \textbf{a}, $\mathrm{HCN \leftrightarrow HNC}$ (\XtbHcnMepBarrier{}\,eV) and \textbf{b}, vinyl alcohol $\leftrightarrow$ acetaldehyde (\XtbVinylMepBarrier{}\,eV).}
  \label{supfig:xtb_mep}
\end{figure}

Supplementary Table~\ref{tab:si_model} collects representative analytical, cluster, slab and
GFN2-xTB comparisons across optimizers (L-BFGS versus FIRE~2.0), initial path
guesses (linear, arc, IDPP, or Morse geodesic), and rotational perturbations
(\(0^\circ\) to \(45^\circ\)); Supplementary Fig.~\ref{supfig:xtb_mep} shows
the converged GFN2-xTB minimum-energy paths.

\begin{table}[htbp]
  \centering
  \footnotesize
  \caption{Representative analytical, cluster, slab and GFN2-xTB comparisons.}
  \label{tab:si_model}
  \begin{tabular}{@{}llllrrrr@{}}
    \toprule
    System & Method (Opt. / Init.) & Desc. & Conv. & Calls & $\Delta E^\ddagger$ (eV) & $\mu_0$ ($\mathrm{eV/\text{\AA}^2}$) & Idx \\
    \midrule
    \NebSiModelRows
    \bottomrule
  \end{tabular}
\end{table}

The Kabsch-aligned Cartesian band of the main text removes rotation and
translation at every step by fitting each image onto its predecessor, which
resets the quasi-Newton history, and no run reached the force tolerance within
the step budget. It tests per-step rotation removal rather than endpoint
pre-alignment. On
\(\mathrm{LJ}_7\) the SOAP and ACE bands miss the force tolerance from the
unrotated endpoints (\(0^\circ\)), and the Morse-pair band converges at every
angle. The converged
\(\mathrm{LJ}_7\) bands end on different index-1 saddles of the cluster
(barriers \(\NebLjBarrierMin{}\)--\(\NebLjBarrierMax{}\,\varepsilon\)). The comparison on that system is
therefore of cost and success rather than of one common path.
\section{Tangent and spring ablation across foundation MLIP tasks}

Supplementary Table~\ref{tab:si_tangent_ablation} summarizes six tangent and spring
combinations of \texttt{rgsaddle::DescriptorBandSession}, including DNEB
coupling, on \TablImprovedTotal{} foundation-MLIP Baker tasks
(UMA-S-1.1 and Metatomic PET-MAD~s~v1.5.0, five interior images, IDPP
initialization, \(\lambda = 10^{-2}\) and a 200-step limit).

\begin{table}[htbp]
  \centering
  \footnotesize
  \caption{Summary of modular descriptor-space band configurations across \TablImprovedTotal{} foundation MLIP Baker reactions (six variants each, 48 runs).}
  \label{tab:si_tangent_ablation}
  \begin{tabular}{@{}llllrr@{}}
    \toprule
    Variant & Tangent & Spring Policy & DNEB & Certified TS & Median Calls \\
    \midrule
    \texttt{improved\_ew\_high} & Improved (H--J) & Energy-weighted (higher) & Off & \textbf{\TablImprovedConv{}/\TablImprovedTotal{}} & \TablImprovedMedCalls{} \\
    \texttt{improved\_dneb} & Improved (H--J) & Energy-weighted (higher) & On & \textbf{\TablDnebConv{}/\TablDnebTotal{}} & \TablDnebMedCalls{} \\
    \texttt{improved\_ew\_low} & Improved (H--J) & Energy-weighted (lower) & Off & \TablEwLowConv{}/\TablEwLowTotal{} & \TablEwLowMedCalls{} \\
    \texttt{improved\_uniform} & Improved (H--J) & Uniform $k^{\mathrm{sp}}$ & Off & \TablUniformConv{}/\TablUniformTotal{} & \TablUniformMedCalls{} \\
    \texttt{simple\_ew\_high} & Simple bisector & Energy-weighted (higher) & Off & \TablSimpleConv{}/\TablSimpleTotal{} & \TablSimpleMedCalls{} \\
    \texttt{spline\_ew\_high} & Cubic spline & Energy-weighted (higher) & Off & \TablSplineConv{}/\TablSplineTotal{} & \TablSplineMedCalls{} \\
    \bottomrule
  \end{tabular}
\end{table}
\section{OCI-NEB with Riemannian bands}
\label{sec:si_ocineb}

Off-path climbing-image NEB (OCI-NEB) switches between the band and a
single-ended dimer on the climbing image, on a force threshold relative to the
initial path and on the alignment of the dimer mode with the band tangent.
The published tests take forces, curvature and alignment in the Euclidean
metric. We ran the same Baker tasks
(\OcinebTotalRuns{} runs) with Cartesian bands, with Riemannian bands and the
unchanged Euclidean handoff, and with Riemannian bands whose handoff tests and
minimum-mode search are evaluated in \(G_{\lambda}\).

On UMA-S-1.1, Riemannian OCI-NEB converged on
\(\OcinebUmaSoapConv{}/\OcinebUmaSoapTotal{}\) tasks with SOAP and reached
certified saddles on \(\OcinebUmaAceCert{}/\OcinebUmaAceTotal{}\) (ACE) and
\(\OcinebUmaMorseCert{}/\OcinebUmaMorseTotal{}\) (Morse-pair) tasks, against
\(\OcinebUmaCartConv{}/\OcinebUmaCartTotal{}\) converged for Cartesian OCI-NEB.
Among converged runs the Riemannian OCI-NEB bands need more force calls than the
Cartesian ones (SOAP \(\MlipSoapOciCallsRatio{}\times\), 95\% CrI
\([\MlipSoapOciCallsRatioLo{}, \MlipSoapOciCallsRatioHi{}]\)). With the
handoff and the search in the metric of the band, SOAP certifies
\(\OcinebUmaSoapMetricCert{}/\OcinebUmaSoapMetricTotal{}\) saddles on
UMA-S-1.1 and \(\OcinebPetSoapMetricCert{}/\OcinebPetSoapMetricTotal{}\) on
PET-MAD in \(\OcinebSoapMetricCalls{}\) force calls, against
\(\OcinebCartCalls{}\) for Cartesian OCI-NEB
(\(\MlipSoapMetricOciCallsRatio{}\times\), 95\% CrI
\([\MlipSoapMetricOciCallsRatioLo{}, \MlipSoapMetricOciCallsRatioHi{}]\)); ACE
and Morse-pair use \(\OcinebAceMetricCalls{}\) and
\(\OcinebMorseMetricCalls{}\). In the
paired converged trajectories (\texttt{mlip\_ocineb.csv}), Cartesian
bands hand off once, near convergence. On Riemannian bands, whose alignment
differs from that of the Euclidean dimer, the Euclidean force and curvature
tests trigger the handoff early. On Diels--Alder
the Euclidean handoff costs the SOAP band \(\UmaDaSoapOcinebCalls{}\) calls
against \(\UmaDaCartOcinebCalls{}\) for Cartesian OCI-NEB. On Claisen the
Euclidean handoff leaves the concerted valley on every chart. ACE and
Morse-pair stop on index-1 points of the dissociated region
(\(\OcClaisenAceBarrier{}\) and \(\OcClaisenMorseBarrier{}\,\mathrm{eV}\),
\(\mu_0 = \OcClaisenAceLam{}\) and
\(\OcClaisenMorseLam{}\,\mathrm{eV/\text{\AA}^2}\)) in
\(\OcClaisenAceCalls{}\) and \(\OcClaisenMorseCalls{}\) calls, and SOAP and
Cartesian OCI-NEB exhaust their budgets there
(\(\OcClaisenSoapBarrier{}\) and \(\OcClaisenCartBarrier{}\,\mathrm{eV}\)).
The metric handoff is a threshold on the metric-weighted force
\(\|\nabla E\|_{G_{\lambda}^{-1}}\), with a dimer rotation that minimizes the
Rayleigh quotient of \(G_{\lambda}^{-1/2} H G_{\lambda}^{-1/2}\). With it, all
three charts certify the concerted Claisen saddle
(\(\OcClaisenSoapMetricBarrier{}\), \(\OcClaisenAceMetricBarrier{}\) and
\(\OcClaisenMorseMetricBarrier{}\,\mathrm{eV}\)) in
\(\OcClaisenSoapMetricCalls{}\), \(\OcClaisenAceMetricCalls{}\) and
\(\OcClaisenMorseMetricCalls{}\) calls.
\section{Local relaxation, numerical check of Proposition 1 and aKMC discovery}

\begin{figure}[htbp]
  \centering
  \includegraphics[width=\textwidth]{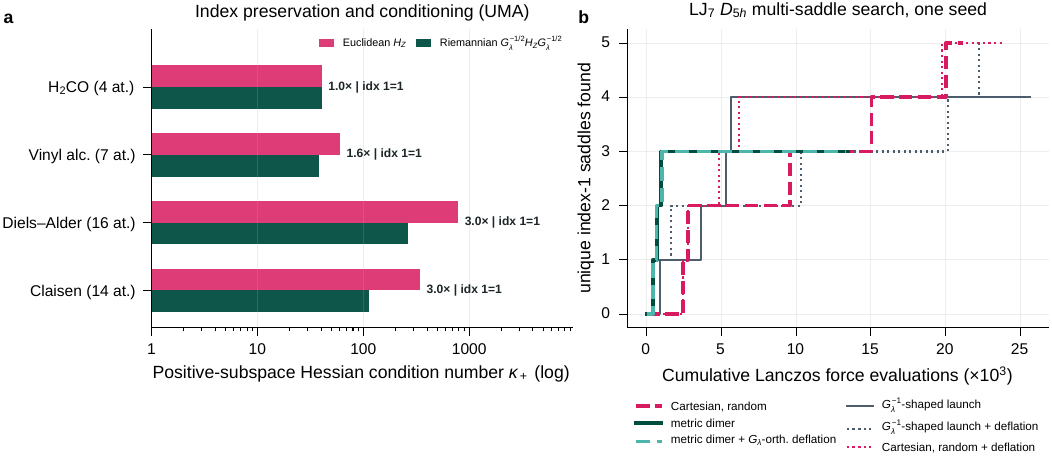}
  \caption{\textbf{Numerical check of Morse-index preservation and single-seed $\mathrm{LJ}_7$ multi-saddle discovery.}
  \textbf{a}, Positive-subspace reduced Hessian condition number $\kappa_+$ on four certified UMA-S-1.1 transition structures before and after $G_\lambda^{-1/2} H_Z G_\lambda^{-1/2}$ whitening (\SylvesterMatched{}/\SylvesterChecked{} index-1 matches).
  \textbf{b}, Cumulative unique index-1 mechanisms discovered from the $\mathrm{LJ}_7$ $D_{5\mathrm{h}}$ minimum in one seed across six launch, search and deflation policies (\MsSeedLaunches{} Lanczos launches each; paired \MsSeedCount{}-seed statistics across all seven policies, including the Kabsch-displacement deflation control and the whitened metric-dimer policies, appear in Supplementary Table~\ref{tab:si_multisaddle}).}
  \label{supfig:multisaddle}
\end{figure}

Supplementary Tables~\ref{tab:si_rgmin}--\ref{tab:si_multisaddle} and Supplementary
Figs.~\ref{supfig:multisaddle} and \ref{supfig:rgmin_relax} collect the results for local minimization,
the numerical check of Proposition~1 and single-ended discovery.

The local minimization runs
use \texttt{rgmin} (\RgminRunsTotal{} foundation-MLIP runs across
\RgminSolversTotal{} solvers). The unit-trace OAS \texttt{DescriptorManifold}
and Oren--Luenberger \texttt{DescriptorPrecon} solvers converge on every task
(\(\RgminMorseManifoldConv{}/\RgminMorseManifoldTotal{}\) for the Morse-pair
manifold solver). In raw totals the Morse-pair manifold and preconditioned
solvers use \(\RgminMorseManifoldCutPct{}\)\% and
\(\RgminMorsePreconCutPct{}\)\% fewer evaluations than Euclidean L-BFGS. The
hierarchical ratio of the Morse-pair manifold solver is
\(\RgminMorseManifoldCallsRatio{}\times\) (95\% CrI
\([\RgminMorseManifoldCallsRatioLo{}, \RgminMorseManifoldCallsRatioHi{}]\),
\(P(<1)=\RgminMorseManifoldCallsPbelow{}\)), consistent with no change.
The Riemannian SOAP ratio is
\(\RgminSoapManifoldCallsRatio{}\times\)
(\([\RgminSoapManifoldCallsRatioLo{}, \RgminSoapManifoldCallsRatioHi{}]\)). On
the \RgminSoapSameMinTasks{} tasks where it ends in the Euclidean minimum, to
within \(\RgminSameMinTolMeV{}\,\mathrm{meV}\), SOAP needs
\RgminSoapSameMinEvals{} evaluations against \RgminEuclSameMinEvals{}, fewer
on \RgminSoapSameMinWins{} tasks, more on \RgminSoapSameMinLosses{} and equal on \RgminSoapSameMinTies{}.

Dense Jacobi
eigensolves illustrate Proposition~1 on converged UMA-S-1.1 Baker transition
structures and give the positive-subspace condition numbers \(\kappa_+\) and
the minimum-mode Hessian-vector product counts. Lanczos
Hessian-vector products fall on Claisen
(\(\SylClaisenHvpEucl{} \to \SylClaisenHvpRiem{}\)) and vinyl alcohol
(\(\SylVinylHvpEucl{} \to \SylVinylHvpRiem{}\)) and rise on Diels--Alder
(\(\SylDaHvpEucl{} \to \SylDaHvpRiem{}\); Supplementary Table~\ref{tab:si_multisaddle}), and a lower
\(\kappa_+\) alone therefore does not make the whitened eigenproblem cheaper.

Single-ended Lanczos escapes
from \(\mathrm{LJ}_7\) \(D_{5\mathrm{h}}\) use
\MsSeedCount{} paired random seeds and \MsSeedLaunches{} launches per policy.
A policy is the rule that sets the launch direction, and main-text Methods
defines the \(G_{\lambda}^{-1}\)-shaped launch, deflation and the energy check.
The seven policies are five launch-geometry and deflation policies and two
whitened metric-dimer policies. The five include
\(G_{\lambda}\)-orthogonalized SOAP deflation and the two Cartesian deflation
controls, the unraised SOAP covector \(J_0^{\top}\Delta p\) (not multiplied by
the inverse metric) and the Kabsch displacement. The whitened
metric dimer uses minimum-eigenvalue step scaling and the same
\MsSeedMdimIters{}-iteration budget as the Euclidean dimer. The
\MsSeedCount{}-seed means are in main-text Fig.~2b and one seed in
Supplementary Fig.~\ref{supfig:multisaddle}.

Shaping only the launch direction by \(G_{\lambda}^{-1}\), with the search
left to the Euclidean dimer, changes the yield by
\(\MsSeedRiemHitDiff{} \pm \MsSeedRiemHitDiffSe{}\) hits
(\(\MsSeedRiemHits{}\); \(\MsSeedDeflHits{}\) with
\(G_{\lambda}\)-orthogonalized deflation). Deflating Cartesian launches lowers the yield in both forms. Projecting out the
unraised SOAP covector changes hits by
\(\MsSeedCartDeflHitDiff{} \pm \MsSeedCartDeflHitDiffSe{}\)
(\(\MsSeedCartDeflHits{}\), \(\MsSeedCartDeflCallsDiff{}\) calls), and
projecting out Kabsch-aligned Cartesian displacements changes hits by
\(\MsSeedKabschHitDiff{} \pm \MsSeedKabschHitDiffSe{}\)
(\(\MsSeedKabschHits{}\), \(\MsSeedKabschCallsDiff{}\) calls). The metric dimer finds fewer distinct mechanisms than Cartesian random
launches, \(\MsSeedMdimUnique{}\) against \(\MsSeedCartUnique{}\)
(\(\MsSeedMdimUniqueDiff{} \pm \MsSeedMdimUniqueDiffSe{}\)); the
\(G_{\lambda}^{-1}\)-shaped launches find \(\MsSeedRiemUnique{}\). The metric
search therefore certifies more saddles per force call and returns to the
same low mechanisms more often.

\begin{table}[htbp]
  \centering
  \footnotesize
  \caption{Local relaxation across \RgminDataEuclRuns{} foundation MLIP Baker tasks (6 UMA-S-1.1 + 6 PET-MAD, $F_{\max}\le 0.02\,\text{eV/\AA}$, 250-eval budget, \RgminRunsTotal{} runs across \RgminSolversTotal{} solvers).}
  \label{tab:si_rgmin}
  \begin{tabular}{@{}llrrr@{}}
    \toprule
    \texttt{rgmin} Solver & Metric / Preconditioner & Converged & Median Evals & Total Evals \\
    \midrule
    \texttt{lbfgs\_euclidean} & Euclidean $I_{3N}$ & \RgminEuclConv{}/\RgminEuclTotal{} & \RgminEuclMedEvals{} & \RgminEuclTotCell{} \\
    \texttt{lbfgs\_lindh} & Lindh model Hessian & \RgminLindhConv{}/\RgminLindhTotal{} & \RgminLindhMedEvals{} & \RgminLindhTotCell{} \\
    \texttt{rlbfgs\_rigid} & \texttt{RigidQuotient} manifold & \RgminRigidRlbfgsConv{}/\RgminRigidRlbfgsTotal{} & \RgminRigidRlbfgsMedEvals{} & \RgminRigidTotCell{} \\
    \texttt{lbfgs\_soap\_precon} & OAS SOAP $P^{-1}$ (Oren--Luenberger) & \RgminSoapPreconConv{}/\RgminSoapPreconTotal{} & \RgminSoapPreconMedEvals{} & \RgminSoapPreconTotCell{} \\
    \texttt{lbfgs\_morse\_precon} & OAS Morse $P^{-1}$ (Oren--Luenberger) & \RgminMorsePreconConv{}/\RgminMorsePreconTotal{} & \textbf{\RgminMorsePreconMedEvals{}} & \RgminMorsePreconTotCell{} \\
    \texttt{rlbfgs\_soap\_manifold} & OAS SOAP \texttt{DescriptorManifold} ($\widehat{G}_{\mathrm{OAS}}$) & \RgminSoapManifoldConv{}/\RgminSoapManifoldTotal{} & \RgminSoapManifoldMedEvals{} & \RgminSoapManifoldTotCell{} \\
    \texttt{rlbfgs\_morse\_manifold} & OAS Morse \texttt{DescriptorManifold} ($\widehat{G}_{\mathrm{OAS}}$) & \RgminMorseManifoldConv{}/\RgminMorseManifoldTotal{} & \RgminMorseManifoldMedEvals{} & \RgminMorseManifoldTotCell{} \\
    \bottomrule
  \end{tabular}
\end{table}

\begin{table}[htbp]
  \centering
  \scriptsize
  \renewcommand{\arraystretch}{0.94}
  \caption{Numerical check of Morse-index preservation (Proposition~1), positive-subspace conditioning $\kappa_+$ (with Ratio $= \kappa_+(H_Z)/\kappa_+(G_\lambda^{-1/2} H_Z G_\lambda^{-1/2})$), and minimum-mode Hessian-vector product (HVP) counts on the reduced internal Hessian $H_Z = Z^\top H_E Z$ of converged UMA-S-1.1 Baker transition structures, plus the paired \MsSeedCount{}-seed $\mathrm{LJ}_7$ $D_{5\mathrm{h}}$ single-ended multi-saddle ablation (\MsSeedLaunches{} Lanczos launches per seed across seven policies; paired differences $\Delta$ are mean $\pm$ s.e.\ versus \texttt{cartesian\_random}, with W/L counting seeds with higher/lower index-1 hits, using $G_\lambda$-orthogonalized SOAP deflation for \texttt{riemannian\_deflated} and \texttt{metric\_dimer\_deflated}; all seven policies run with a budget of \MsSeedMdimIters{} dimer iterations).}
  \label{tab:si_multisaddle}
  \resizebox{\textwidth}{!}{\begin{tabular}{@{}lrrrrrrrr@{}}
    \toprule
    UMA Saddle ($N$ at.) & $k_{\mathrm{int}}$ & Idx ($H_Z$) & Idx ($G_\lambda^{-1/2} H_Z G_\lambda^{-1/2}$) & $\kappa_+(H_Z)$ & $\kappa_+(G_\lambda^{-1/2} H_Z G_\lambda^{-1/2})$ & Ratio & HVP (Eucl.) & HVP (Riem.) \\
    \midrule
    03 $\mathrm{H_2CO}$ (4) & 6 & 1 & 1 & \SylHtwoCoKEucl{} & \SylHtwoCoKRiem{} & \SylHtwoCoRatioCell{} & \SylHtwoCoHvpEucl{} & \SylHtwoCoHvpRiem{} \\
    14 Vinyl alc. (7) & 15 & 1 & 1 & \SylVinylKEucl{} & \SylVinylKRiem{} & \SylVinylRatioCell{} & \SylVinylHvpEucl{} & \SylVinylHvpRiem{} \\
    09 Diels--Alder (16) & 42 & 1 & 1 & \SylDaKEucl{} & \SylDaKRiem{} & \SylDaRatioCell{} & \SylDaHvpEucl{} & \SylDaHvpRiem{} \\
    17 Claisen (14) & 36 & 1 & 1 & \SylClaisenKEucl{} & \SylClaisenKRiem{} & \SylClaisenRatioCell{} & \SylClaisenHvpEucl{} & \SylClaisenHvpRiem{} \\
    \midrule
    \multicolumn{3}{@{}l}{$\mathrm{LJ}_7$ $D_{5\mathrm{h}}$ Policy (\MsSeedCount{} seeds $\times$ \MsSeedLaunches{} launches)} & Hits & $\Delta$ Hits (W/L) & Unique & $\Delta$ Unique & Calls & $\Delta$ Calls \\
    \midrule
    \multicolumn{3}{@{}l}{\texttt{cartesian\_random} (\texttt{eOn} baseline)} & \MsSeedCartHits{} & --- & \MsSeedCartUnique{} & --- & \MsSeedCartCalls{} & --- \\
    \multicolumn{3}{@{}l}{\texttt{cartesian\_deflated} (Cart.\ + SOAP $J_0^\top\Delta p$)} & \MsSeedCartDeflHits{} & $\MsSeedCartDeflHitDiff{}\pm\MsSeedCartDeflHitDiffSe{}$ (\MsSeedCartDeflHitWins{}/\MsSeedCartDeflHitLosses{}) & \MsSeedCartDeflUnique{} & $\MsSeedCartDeflUniqueDiff{}\pm\MsSeedCartDeflUniqueDiffSe{}$ & \MsSeedCartDeflCalls{} & \MsSeedCartDeflCallsDiff{} \\
    \multicolumn{3}{@{}l}{\texttt{cartesian\_kabsch\_deflated} (Cart.\ + Kabsch $\Delta x$)} & \MsSeedKabschHits{} & $\MsSeedKabschHitDiff{}\pm\MsSeedKabschHitDiffSe{}$ (\MsSeedKabschHitWins{}/\MsSeedKabschHitLosses{}) & \MsSeedKabschUnique{} & $\MsSeedKabschUniqueDiff{}\pm\MsSeedKabschUniqueDiffSe{}$ & \MsSeedKabschCalls{} & \MsSeedKabschCallsDiff{} \\
    \multicolumn{3}{@{}l}{\texttt{riemannian\_g\_inv} ($G_\lambda^{-1}$-shaped)} & \MsSeedRiemHits{} & $\MsSeedRiemHitDiff{}\pm\MsSeedRiemHitDiffSe{}$ (\MsSeedRiemHitWins{}/\MsSeedRiemHitLosses{}) & \MsSeedRiemUnique{} & $\MsSeedRiemUniqueDiff{}\pm\MsSeedRiemUniqueDiffSe{}$ & \MsSeedRiemCalls{} & \MsSeedRiemCallsDiff{} \\
    \multicolumn{3}{@{}l}{\texttt{riemannian\_deflated} ($G_\lambda^{-1}$ + $G_\lambda$-orth.\ SOAP defl.)} & \MsSeedDeflHits{} & $\MsSeedDeflHitDiff{}\pm\MsSeedDeflHitDiffSe{}$ (\MsSeedDeflHitWins{}/\MsSeedDeflHitLosses{}) & \MsSeedDeflUnique{} & $\MsSeedDeflUniqueDiff{}\pm\MsSeedDeflUniqueDiffSe{}$ & \MsSeedDeflCalls{} & \MsSeedDeflCallsDiff{} \\
    \multicolumn{3}{@{}l}{\texttt{metric\_dimer} (whitened $y=L^\top x$)} & \MsSeedMdimHits{} & $\MsSeedMdimHitDiff{}\pm\MsSeedMdimHitDiffSe{}$ (\MsSeedMdimHitWins{}/\MsSeedMdimHitLosses{}) & \MsSeedMdimUnique{} & $\MsSeedMdimUniqueDiff{}\pm\MsSeedMdimUniqueDiffSe{}$ & \MsSeedMdimCalls{} & \MsSeedMdimCallsDiff{} \\
    \multicolumn{3}{@{}l}{\texttt{metric\_dimer\_deflated} (whitened + $G_\lambda$-orth.\ SOAP defl.)} & \MsSeedMdimDeflHits{} & $\MsSeedMdimDeflHitDiff{}\pm\MsSeedMdimDeflHitDiffSe{}$ (\MsSeedMdimDeflHitWins{}/\MsSeedMdimDeflHitLosses{}) & \MsSeedMdimDeflUnique{} & $\MsSeedMdimDeflUniqueDiff{}\pm\MsSeedMdimDeflUniqueDiffSe{}$ & \MsSeedMdimDeflCalls{} & \MsSeedMdimDeflCallsDiff{} \\
    \bottomrule
  \end{tabular}}
\end{table}

\section{Claisen IRC connectivity and rigid endpoint rotation sweep}

Supplementary Table~\ref{tab:si_claisen_irc} reports the connectivity of the three
converged Riemannian UMA-S-1.1 Claisen index-1 saddles and of the highest
image of the Cartesian band. Each structure is displaced along
its lowest Hessian eigenmode (\(\pm 0.05\,\text{\AA}\)) and relaxed by
steepest descent to the neighboring minima. The RMS distance-matrix discrepancy
is measured
against the Baker Claisen reactant (\(E_{\mathrm{R}} = \UmaClaisenReactantEFull{}\,\mathrm{eV}\))
and product (\(E_{\mathrm{P}} = \UmaClaisenProductEFull{}\,\mathrm{eV}\)). All three Riemannian
OAS saddles (SOAP, ACE and Morse-pair) connect the Claisen endpoints,
whereas both branches from the Cartesian endpoint at
\(\UmaClaisenCartBarrier{}\,\mathrm{eV}\), the dissociated radical pair, terminate
on a high-energy radical-pair plateau (\(\ClaisenIrcCartPlateauE{}\,\mathrm{eV}\)).

\begin{table}[htbp]
  \centering
  \scriptsize
  \renewcommand{\arraystretch}{0.92}
  \caption{Forward and backward steepest-descent IRC connectivity from the three Riemannian UMA-S-1.1 Claisen saddles and the Cartesian endpoint (distance-matrix RMS discrepancies in \AA{} of the branch that ends nearer the reactant, $d\!\to\!\mathrm{R}$, and of the branch that ends nearer the product, $d\!\to\!\mathrm{P}$).}
  \label{tab:si_claisen_irc}
  \begin{tabular}{@{}lrrrrrrrrl@{}}
    \toprule
    Structure & $\Delta E^\ddagger$ (eV) & $\mu_0$ ($\mathrm{eV/\text{\AA}^2}$) & C2--O5 (\AA) & C0--C4 (\AA) & $E_+$ (eV) & $E_-$ (eV) & $d\!\to\!\mathrm{R}$ & $d\!\to\!\mathrm{P}$ & Connects R--P \\
    \midrule
    \ClaisenIrcSiRows
    \bottomrule
  \end{tabular}
\end{table}

Supplementary Table~\ref{tab:si_rot_sweep} reports the \(0^\circ\)--\(180^\circ\) rigid endpoint
rotation sweep in \(30^\circ\) increments on UMA-S-1.1 HCN and
\(\mathrm{H_2CO}\). The OAS SOAP and Morse-pair bands converge at all
\RotSweepSoapHcnTotal{} HCN angles
(\(\RotSweepSoapHcnConv{}/\RotSweepSoapHcnTotal{}\)), with one call count at every angle: HCN has
\(\rho_{\mathrm{OAS}} = 1\), so both charts give the same band and the band is
invariant under the rotation. Cartesian CI-NEB
fails at \(\RotHcnCartFailedAngles{}^\circ\), and Kabsch-aligned CI-NEB fails at
every angle. The band
forces are equivariant under the rotation. The SOAP band converges at every
\(\mathrm{H_2CO}\) angle. The Morse-pair failures at
\(\RotHtwoCoMorseFailedAngles{}^\circ\) are therefore attributed to steric
clashes in the unaligned Euclidean IDPP guesses, and path initialization still
benefits from endpoint pre-alignment.

\begin{table}[htbp]
  \centering
  \scriptsize
  \renewcommand{\arraystretch}{0.90}
  \caption{Rigid endpoint rotation sweep ($0^\circ$--$180^\circ$ in $30^\circ$ steps) on UMA-S-1.1 HCN and $\mathrm{H_2CO}$ (force calls; asterisk marks failure to converge within 250 steps).}
  \label{tab:si_rot_sweep}
  \begin{tabular}{@{}lrrrr@{\hspace{1.2em}}rrrr@{}}
    \toprule
    & \multicolumn{4}{c}{UMA-S-1.1 HCN ($\Delta E^\ddagger = \RotHcnRefBarrier{}\,\mathrm{eV}$)} & \multicolumn{4}{c}{UMA-S-1.1 $\mathrm{H_2CO}$ ($\Delta E^\ddagger = \RotHtwoCoRefBarrier{}\,\mathrm{eV}$)} \\
    \cmidrule(lr){2-5}\cmidrule(lr){6-9}
    Angle & Cart. & Kabsch & SOAP OAS & Morse OAS & Cart. & Kabsch & SOAP OAS & Morse OAS \\
    \midrule
    \RotSiRows
    \midrule
    \RotSiConvRow
    \bottomrule
  \end{tabular}
\end{table}
\section{Bayesian model diagnostics and model comparison}

Force calls are counts and success is binary. Every method runs on the same tasks, so runs on one task are not
independent. We therefore follow the Bayesian generalized linear mixed-model
analysis of Ref.~\cite{goswamiBayesianHierarchicalModels2025} instead of
comparing runs task by task. A task \(j\) is one reaction on one potential
with one endpoint orientation and one initial path, and observation \(i\) is
one method on that task. Every model carries a random intercept
\(u_j \sim \mathcal{N}(0, \sigma_u^2)\), which absorbs how hard the task is,
so the fixed effects measure the change due to the method alone.

A run succeeds when it converges to an index-1 saddle whose barrier lies
within \(\StatsBarrierTolMeV{}\,\mathrm{meV}\) of the task reference, the
median barrier of all converged runs on that task. Three of the four compared methods are Riemannian, so the
reference is set mostly by them, and only the Claisen assignment is supported
by IRC integration. A converged band on a
different structure, such as the dissociated Cartesian Claisen endpoint on
UMA-S-1.1, therefore counts as a failure. On the model surfaces, where
\(\mathrm{LJ}_7\) has several legitimate index-1 saddles, success is
convergence to an index-1 saddle. The Kabsch-aligned Cartesian runs
(\StatsKabschConverged{} of \StatsKabschRuns{} converged) are reported as
counts and left out of the models.

Force calls of successful runs follow a negative binomial model with a log
link~\cite{oharaNotLogtransformCount2010},
\begin{equation}
\begin{aligned}
  \mathrm{Calls}_{ij} &\sim \mathrm{NegBinomial}\bigl(\mathbb{E}[\mathrm{Calls}_{ij}], \phi_{\mathrm{NB}}\bigr), \\
  \log \mathbb{E}[\mathrm{Calls}_{ij}] &= \beta_0 + \mathbf{x}_{ij}^{\top}\boldsymbol{\beta} + u_j ,
\end{aligned}
\label{eq:stats_nb}
\end{equation}
and success of all runs follows a Bernoulli model with a logit link,
\begin{equation}
  \mathrm{Success}_{ij} \sim \mathrm{Bernoulli}(\pi_{ij}), \qquad
  \operatorname{logit} \pi_{ij} = \beta_0 + \mathbf{x}_{ij}^{\top}\boldsymbol{\beta} + u_j .
\label{eq:stats_bern}
\end{equation}
The design vector \(\mathbf{x}_{ij}\) holds treatment-coded indicators. The
reference level is the Cartesian chart for bands, Euclidean L-BFGS for local
relaxation, and the improved tangent with higher-endpoint energy-weighted springs
for the tangent ablation. For
the foundation-potential bands the design holds the chart, the scheme (CI-NEB,
OCI-NEB or metric OCI-NEB) and the potential (UMA-S-1.1 or PET-MAD); we fit the
main-effects model, the chart \(\times\) (scheme \(+\) potential) model and
the full three-way interaction, and report the structure that leave-one-out
cross-validation prefers. Local relaxation uses solver \(+\) potential and
solver \(\times\) potential, and the tangent ablation uses variant \(+\)
potential.

Priors are the same for every model, weakly informative on the effects and
diffuse on the shape:
\(\beta_k \sim \mathcal{N}(0,1)\) on the link scale,
\(\beta_0 \sim \text{Student-}t(3, 0, 2.5)\),
\(\sigma_u \sim \mathrm{Exponential}(1)\) and
\(\phi_{\mathrm{NB}} \sim \mathrm{Gamma}(0.01, 0.01)\). A unit coefficient on the log scale
is a factor of \(e\), so the \(\mathcal{N}(0,1)\) prior keeps effects of a
few-fold plausible without favoring either sign. The models were fitted with
\texttt{brms}~\cite{burknerBrmsPackageBayesian2017} and
Stan~\cite{carpenterStanProbabilisticProgramming2017} using the no-U-turn
sampler~\cite{hoffmanNoUturnSamplerAdaptively2014}, with \StatsChains{} chains
of \StatsIter{} iterations (\StatsWarmup{} warm-up, \StatsDraws{} retained
draws), a target acceptance rate of \(\StatsAdaptDelta{}\) and seed
\StatsSeed{}.

We report the median and 95\% credible interval (CrI) of the multiplicative
change in expected force calls, \(\exp(\beta)\), either as a ratio to the
reference or as a percentage change. Under the log link the task intercept
\(u_j\) cancels, and the ratio is the same for every task. With
interactions the change is computed within each scheme and potential and
averaged over them. Success effects are odds ratios (OR), and success
probabilities averaged over tasks are computed by integrating
\(\operatorname{logit}^{-1}(\beta_0 + \mathbf{x}^{\top}\boldsymbol{\beta} + u)\)
over the random-effect distribution
\(u \sim \mathcal{N}(0, \sigma_u^2)\) using 31-point Gauss--Hermite quadrature
at each posterior draw rather than fixing \(u_j = 0\). An effect is called
credible when its 95\% CrI excludes 1; when the interval includes 1 we report
the posterior probability that the ratio is below 1 and call the data
consistent with no change. Candidate fixed-effect structures are compared by
approximate leave-one-out cross-validation (\(\Delta\)ELPD with its standard
error)~\cite{vehtariPracticalBayesianModel2017}. All \StatsNumModels{} models
reached a rank-normalized
\(\hat{R} \le \StatsMaxRhat{}\)~\cite{vehtariRankNormalizationFoldingLocalization2021}
and bulk and tail effective sample sizes of at least \StatsMinEssBulk{} and
\StatsMinEssTail{}. The number of divergent transitions over all fits is
\StatsDivergences{}.

\begin{figure}[htbp]
  \centering
  \includegraphics[width=\textwidth]{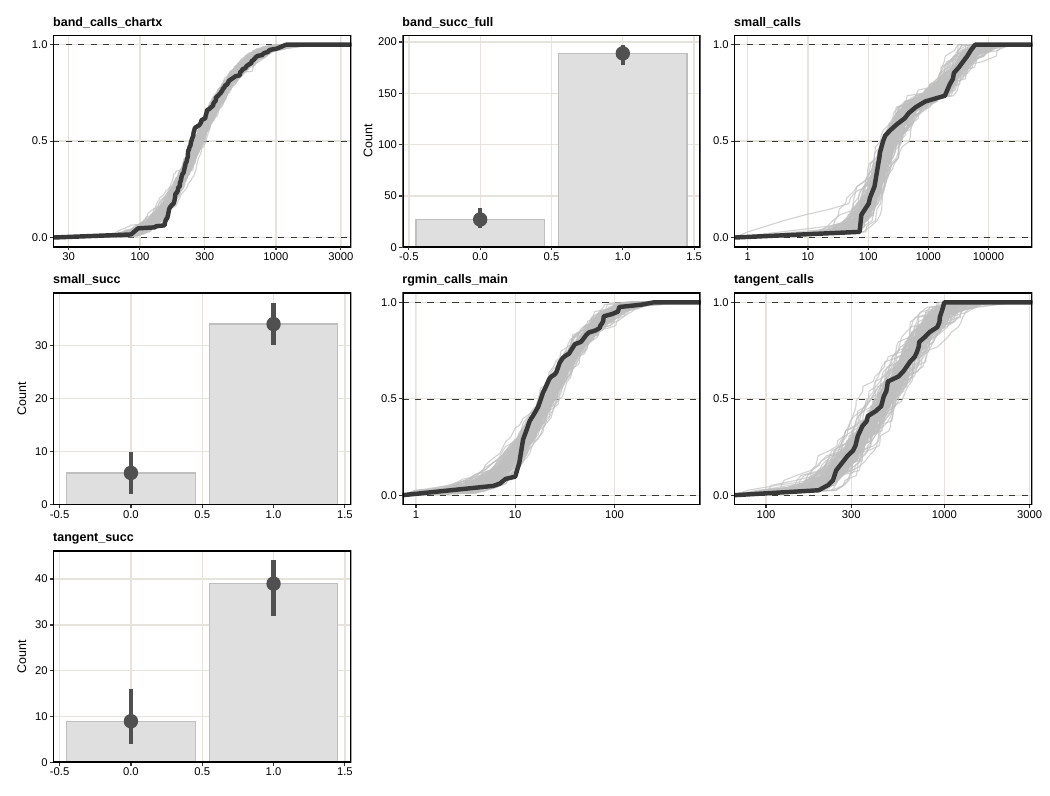}
  \caption{\textbf{Posterior predictive checks of the primary models.} Count models: empirical cumulative distribution of the data (dark) against posterior replications (light), on a log axis. Bernoulli models: observed numbers of failures and successes (bars) against the posterior predictive interval.}
  \label{supfig:stats_ppc}
\end{figure}

Supplementary Table~\ref{suptab:stats_diag} lists, for each model, the largest
rank-normalized \(\hat{R}\), the smallest bulk and tail effective sample sizes
over the population-level, group-level and distributional parameters, and the
number of divergent transitions. Posterior
predictive checks (Supplementary Fig.~\ref{supfig:stats_ppc}) compare the
observed distributions of force calls and success with replicated
data sets drawn from the posterior, and trace plots of the primary models are
in Supplementary Fig.~\ref{supfig:stats_trace}. Supplementary
Table~\ref{suptab:stats_loo} compares the candidate fixed-effect structures by
approximate leave-one-out cross-validation. Its last column counts the
observations whose Pareto \(\hat{k}\) exceeds 0.7, for which the
leave-one-out estimate is less reliable. The preference for the
chart \(\times\) (scheme \(+\) potential) structure quoted in the main text
exceeds twice its standard error.

Two features of the task set bear on the pooled call ratios. HCN has
\(n_{\mathrm{s}} = k_{\mathrm{free}} = 3\) and reaches the clip
\(\rho_{\mathrm{OAS}} = 1\) on every image of every chart, so the SOAP, ACE and Morse-pair
bands of HCN are one band in the Euclidean metric with the rigid modes
removed from the chord, and its gain over the Cartesian band does not come
from a descriptor. On the matched comparisons, in which both bands certify
the same saddle, the geometric-mean call ratio to the Cartesian band is
\(\MlipSoapMatchedGeoRatio{}\times\) (SOAP, \MlipSoapMatchedPairs{} pairs),
\(\MlipAceMatchedGeoRatio{}\times\) (ACE, \MlipAceMatchedPairs{}) and
\(\MlipMorseMatchedGeoRatio{}\times\) (Morse-pair, \MlipMorseMatchedPairs{}).
Without HCN it is \(\MlipSoapNoHcnGeoRatio{}\times\),
\(\MlipAceNoHcnGeoRatio{}\times\) and \(\MlipMorseNoHcnGeoRatio{}\times\)
on \MlipSoapNoHcnPairs{}, \MlipAceNoHcnPairs{} and \MlipMorseNoHcnPairs{}
pairs. The two endpoint orientations of HCN, formaldehyde and vinyl alcohol
enter the models as separate tasks, which treats them as independent and
narrows the intervals relative to a model with orientation nested in
reaction.

\begin{table}[htbp]
  \centering
  \caption{\textbf{Convergence diagnostics of the Bayesian models.} NB, negative binomial; Bern., Bernoulli. \(N\) is the number of runs in the fit.}
  \label{suptab:stats_diag}
  \scriptsize
  \begin{tabular}{l l l r r r r r}
    \toprule
    Model & Family & Formula & \(N\) & max \(\hat{R}\) & min ESS\(_\text{bulk}\) & min ESS\(_\text{tail}\) & Div. \\
    \midrule
    \csname @@input\endcsname stats/diagnostics_table.tex 
    \bottomrule
  \end{tabular}
\end{table}

\begin{table}[htbp]
  \centering
  \caption{\textbf{Leave-one-out comparison of fixed-effect structures.} \(\Delta\)ELPD is relative to the best structure in each group (0 for the best), with its standard error; the last column counts observations whose Pareto \(\hat{k}\) exceeds 0.7, where the importance weights are unreliable.}
  \label{suptab:stats_loo}
  \small
  \begin{tabular}{l l r r r r}
    \toprule
    Group & Model & \(\Delta\)ELPD & SE & ELPD\(_\text{loo}\) & \(\hat{k} > 0.7\) \\
    \midrule
    \csname @@input\endcsname stats/loo_table.tex 
    \bottomrule
  \end{tabular}
\end{table}

\begin{figure}[htbp]
  \centering
  \includegraphics[width=\textwidth]{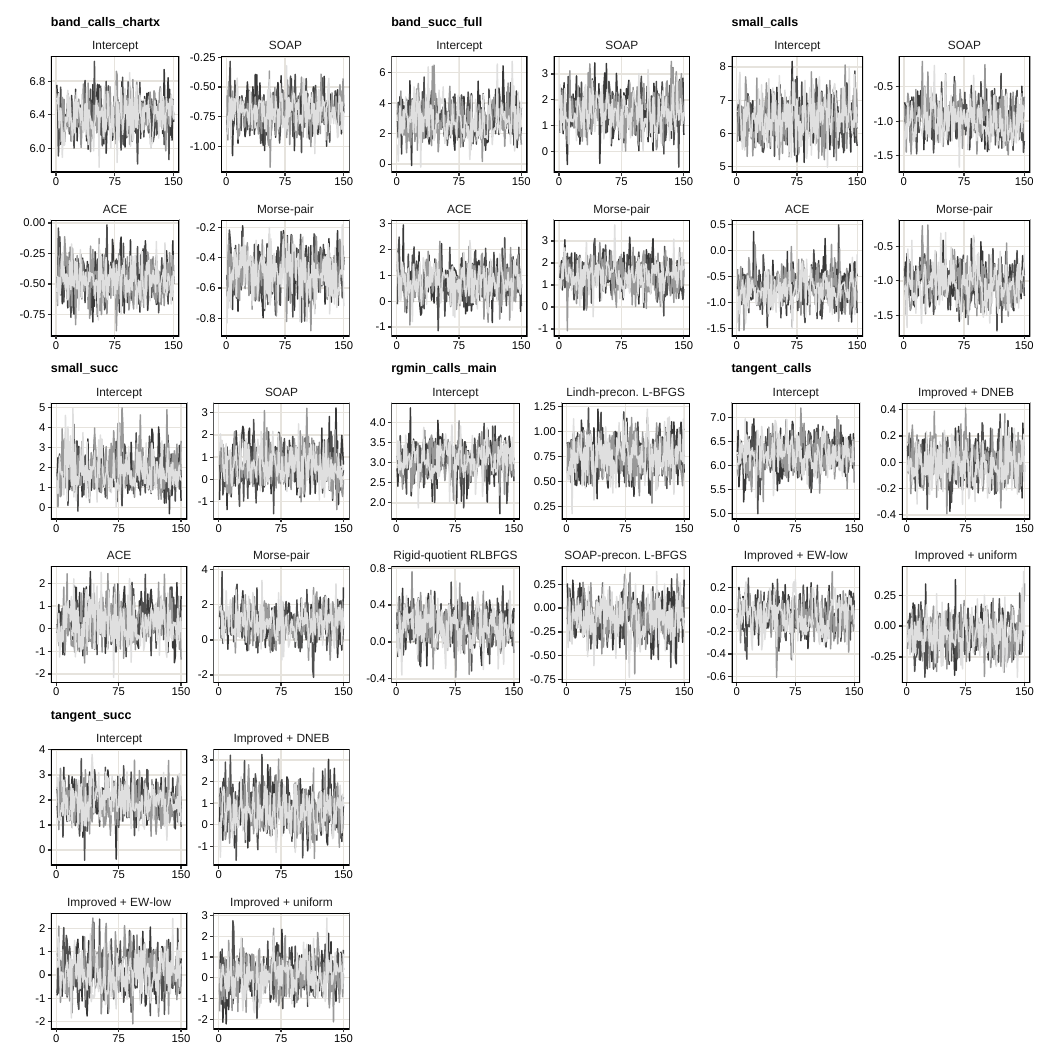}
  \caption{\textbf{Trace plots of the primary models.} Up to four population-level and group-level parameters per model, one line per chain, post-warm-up draws thinned for display.}
  \label{supfig:stats_trace}
\end{figure}

\begin{figure}[htbp]
  \centering
  \includegraphics[width=\textwidth]{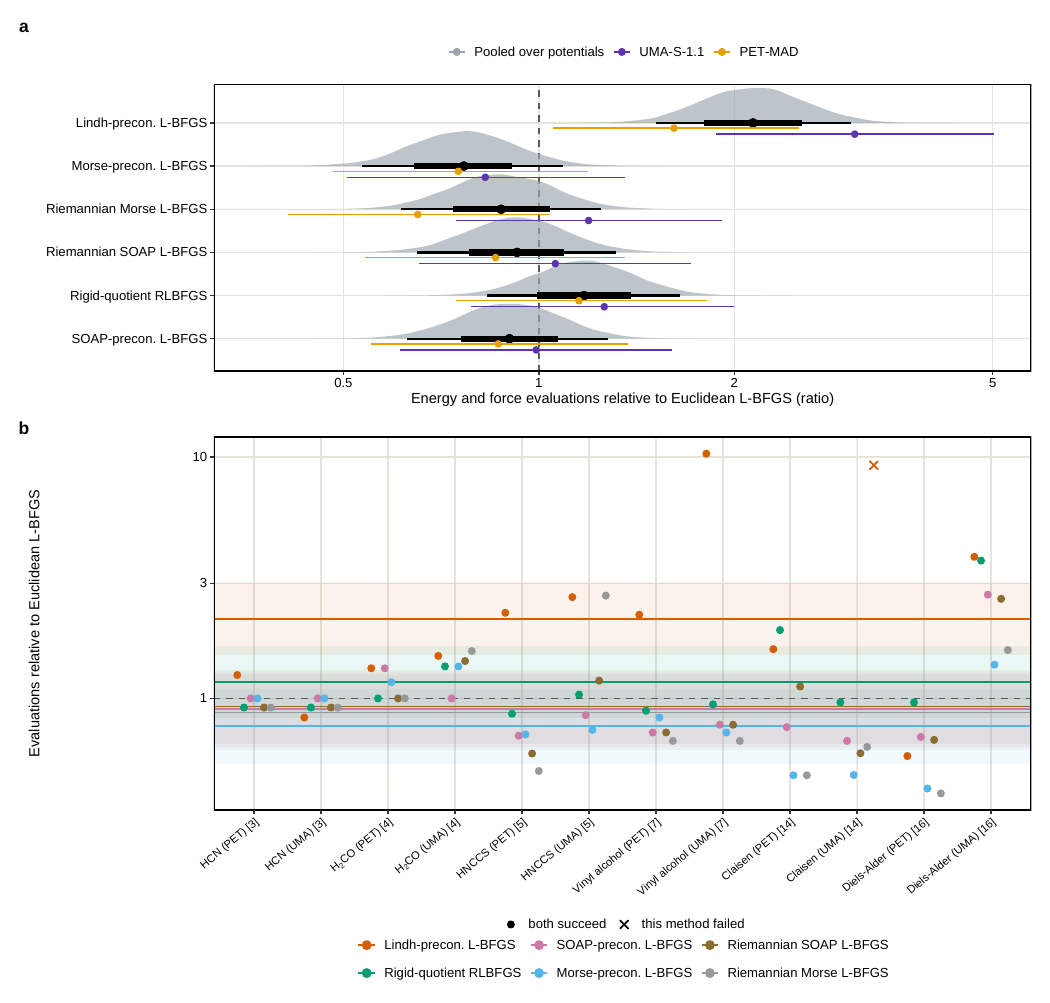}
  \caption{\textbf{Local relaxation solvers on \RgminDataEuclRuns{} foundation-MLIP Baker minimizations from a Bayesian hierarchical model.}
  \textbf{a}, Posterior multiplicative change in evaluations relative to Euclidean L-BFGS averaged over systems, from the solver \(+\) potential model (slabs), with per-potential estimates from the solver \(\times\) potential model (colored 95\% intervals). Intervals that cross the dashed line are consistent with no change.
  \textbf{b}, Per-system evaluation ratios ordered by atom count, with the pooled estimates from \textbf{a} as bands.}
  \label{supfig:rgmin_relax}
\end{figure}
\section{Native \texttt{readcon-db} corpus and \texttt{chemparseplot} workflow}

All \GprDescTotalTraj{} reaction-path trajectories are archived into a single
memory-mapped \texttt{readcon-db} LMDB corpus via
\texttt{rgpycrumbs descriptor pack-corpus}. Every figure is rendered from
generic PEP~723 \texttt{rgpycrumbs descriptor plt-*} commands backed by
\texttt{chemparseplot}. The figures use the color palette
designed by Ruhila Goswami and carry deterministic SHA-256 provenance headers.
\section{Python bindings and trajectory adapters}

The \texttt{rgsaddle} Python wheel compiles the Cap'n-Proto-free
\texttt{descriptor-core} C~ABI directly into \texttt{rgsaddle.\_core} via
\texttt{nanobind}. Base imports require only NumPy, while trajectory adapters
for ASE, \texttt{readcon} and \texttt{chemfiles} load lazily through
\texttt{rgsaddle.adapters.BandFrames} and \texttt{rgsaddle.ase.DescriptorNEB}:

\begin{lstlisting}[language=Python,aboveskip=4pt,belowskip=2pt]
import rgsaddle
from rgsaddle.ase import DescriptorNEB
# 1. Load any trajectory via readcon (.con) or chemfiles (.xyz/.extxyz/.pdb/...)
frames = rgsaddle.from_readcon("band.con")          # preserves cell, fixed mask, energies
band = frames.to_descriptor_band(descriptor="soap", damping=0.0, climb=True)
report = band.run(surface_callback, max_steps=250)  # zero-copy NumPy C ABI
# 2. Or drive any ASE / MLIP calculator directly as a drop-in NEB class
neb = DescriptorNEB.from_chemfiles("band.extxyz", calculator=my_calc, descriptor="soap")
neb.run(fmax=0.03, steps=250)
neb.write_readcon("converged_mep.con")
\end{lstlisting}

\renewcommand{\refname}{Supplementary References}
\bibliographystyle{naturemag}
\bibliography{refs}